%% file: main.tex
\documentclass[11pt,a4paper]{article}
\usepackage{jheppub}
\usepackage[T1]{fontenc}
\usepackage{tikz}
\input{notation}
\hypersetup{
 pdftitle={Revisiting Optimized Path Integrals in Holography: MERA or EMERA?},
 pdfauthor={Yi-Yu Lin, Yong-Kang Li and Dong-Yu Fang},
 pdfdisplaydoctitle=true
}
\title{Revisiting Optimized Path Integrals in Holography:\\MERA or EMERA?}
\author[1,2]{Yi-Yu Lin,}
\author[3]{Yong-Kang Li}
\author[4]{and Dong-Yu Fang}
\affiliation[1]{Center for Mathematics and Interdisciplinary Sciences, Fudan University,\\Shanghai, 200433, China}
\affiliation[2]{Shanghai Institute for Mathematics and Interdisciplinary Sciences (SIMIS),\\Shanghai, 200433, China}
\affiliation[3]{School of Physics Science and Engineering, Tongji University,\\Shanghai, 200092, China}
\affiliation[4]{Department of Physics, Fudan University, Shanghai, 200433, China}
\emailAdd{yiyu@simis.cn}
\emailAdd{liyk@tongji.edu.cn}
\emailAdd{fangdongyu42@gmail.com}
\abstract{Path-integral optimization offers a distinctive route to understanding holographic tensor networks from within continuum quantum field theory. In this paper, we revisit the optimized path integral of Miyaji, Takayanagi and Watanabe, which was originally related to continuous MERA. Inspired by the geometric interpretation of tensor networks proposed by Milsted and Vidal, we turn our attention from the states prepared by the optimized path integral to the linear maps it implements between scales. Through an explicit study of the free massless scalar field on the infinite line, we argue that its more appropriate counterpart is Euclidean MERA rather than ordinary MERA. We explain why the original correspondence with cMERA could nevertheless succeed at the level of states, and discuss the physical significance of distinguishing state matching from map matching in studies of holographic geometry.}
\begin{document}
\maketitle
\flushbottom
\input{sections/01-introduction}
\input{sections/02-background}
\input{sections/03-matching}

\input{sections/04-discussion}
\input{sections/05-outlook}
\acknowledgments
This work is supported by the National Natural Science Foundation of China (NSFC) under Grant No.~12505062.
We thank ChatGPT 6.2 for assistance with English editing and the preparation of the figures, and for discussions of some of the theoretical proofs presented here.

\appendix
\input{appendices/A-identifications}

\input{appendices/B-comparison}
\input{appendices/C-cutoff}
\bibliographystyle{JHEP}
\bibliography{references}
\end{document}

%% file: notation.tex
\newcommand{\R}{\mathbb{R}}
\newcommand{\HH}{\mathcal{H}}
\newcommand{\DD}{\mathcal{D}}
\newcommand{\KK}{\mathcal{K}}
\newcommand{\NN}{\mathcal{N}}
\newcommand{\W}{\mathcal{W}}
\newcommand{\TrM}{\mathcal{T}}
\newcommand{\UV}{\mathrm{UV}}
\newcommand{\IR}{\mathrm{IR}}
\newcommand{\hyp}{\mathrm{hyp}}
\newcommand{\MERA}{\mathrm{MERA}}
\newcommand{\EMERA}{\mathrm{EMERA}}
\newcommand{\CFT}{\mathrm{CFT}}
\newcommand{\TN}{\mathrm{TN}}
\newcommand{\PI}{\mathrm{PI}}
\newcommand{\cl}{\mathrm{cl}}
\newcommand{\Sa}{\mathcal{S}_1}
\newcommand{\Sb}{\mathcal{S}_2}
\newcommand{\ket}[1]{\lvert #1\rangle}
\newcommand{\bra}[1]{\langle #1\rvert}
\newcommand{\braket}[2]{\langle #1\vert #2\rangle}
\newcommand{\mel}[3]{\langle #1\vert #2\vert #3\rangle}
\newcommand{\normmel}[3]{\frac{\mel{#1}{#2}{#3}}{\mel{0}{#2}{0}}}
\newcommand{\normab}[1]{\normmel{\alpha}{#1}{\beta}}
\newcommand{\pU}{\varphi_{\UV}}
\newcommand{\pI}{\varphi_{\IR}}
\newcommand{\pc}{\phi^{\cl}_k}
\newcommand{\Vh}{\widehat V_{\hyp}}
\newcommand{\Vf}{\widehat V_f}
\newcommand{\VE}{\widehat V_{\EMERA}}
\newcommand{\VM}{\widehat V_{\MERA}}
\newcommand{\Vhyper}{V_{\hyp}}
\newcommand{\aUV}{a_{\UV}}
\newcommand{\ud}{\mathrm{d}}
\newcommand{\fstar}{f_*}
\newcommand{\fInv}{f_{\mathrm{inv}}}
\newcommand{\dxM}{\Delta X_M}
\newcommand{\hp}{\widehat\pi}
\newcommand{\hf}{\widehat\phi}
\newcommand{\tv}{\widetilde\varphi}
\newcommand{\tp}{\widetilde\psi}
\newcommand{\fieldket}[1]{\left\lvert #1\right\rangle}
\newcommand{\sect}[1]{section~\ref{sec:#1}}
\newcommand{\app}[1]{appendix~\ref{app:#1}}
\newcommand{\fig}[1]{figure~\ref{fig:#1}}

%% file: sections/01-introduction.tex
\section{Introduction}\label{sec:intro}

Path-integral optimization~\cite{MTW,CaputaPRL,CaputaJHEP} offers a distinctive way of investigating the mechanism of holographic duality~\cite{tHooft,Susskind,Maldacena} (for subsequent work on path-integral optimization, see e.g.~\cite{Circuits,Camargo,Boruch,Cost,Islands,Torus,BhattacharyyaPerturbed2018,CaputaPurification2019,SatoWatanabe2019,JafariTTbar2020,GhodratiWarped2020,CaputaMacCormack2021,AhmadainKlich2021,BoruchHH2021,ChandraCircuit2021,CaputaKasner2022,CamargoQCurvature2022,BaigueraReview2026,CzechComplexity2018}).
What makes this line of research particularly interesting is the prospect of learning directly from continuum quantum field theory what structure and geometric interpretation a tensor network for a CFT should have, even before we know how to construct such a network.
This prospect is especially appealing in view of the fact that early explicit constructions of continuous tensor networks, such as cMERA \cite{Haegeman,Nozaki,MollabashiCMERA,MiyajiBoundaryStates,HungVidalCircle}, 
were largely confined to free field theories (see, however, refs.~\cite{CotlerGaussian2016,CotlerWeak2019,CotlerRGCircuits2019,FernandezInteracting2019,FernandezNonGaussian2020,FernandezStrong2021,FernandezLargeN2022} for extensions to interacting field theories), whereas the CFTs of real interest in holography are strongly interacting.

In this paper we revisit the concrete realization of this idea in the earliest work on the subject~\cite{MTW}.
Taking a free massless scalar field as an example, the authors observed that, in preparing the CFT vacuum by a Euclidean path integral, one can simplify the treatment of high-momentum modes in regions far from the open boundary.
The depth-dependent momentum cutoff they introduced on this basis gave the path integral, originally defined on a flat background, a hyperbolic geometric interpretation.
In particular, explicit field-theoretic calculations in ref.~\cite{MTW} further revealed a nontrivial correspondence between this optimized path integral and the states prepared by cMERA at different scales.

Here, however, we shall argue that the more appropriate counterpart of this optimized path integral is what is known as Euclidean MERA (EMERA)~\cite{MVMERA}, rather than ordinary MERA~\cite{VidalER,VidalMERA,EvenblyVidalTNR,EvenblyVidalTNRMERA}.
We were led to this view by the work of Milsted and Vidal on the geometric interpretation of tensor networks~\cite{MVconformal,MVgeometry,MVMERA}.
Interestingly, their starting point in assigning a geometry to a tensor network was to examine the linear map that the network implements between spatial slices, in place of any particular quantum state that it prepares.
They then asked on which background geometry a CFT path integral would implement the same effective map at low energies.
With this criterion for identifying the geometry, they found that ordinary MERA actually corresponds to a degenerate, null geometry.
It is Euclidean MERA that corresponds to hyperbolic geometry. One obtains it by inserting, between successive coarse-graining layers of ordinary MERA, several rows of tensors that implement Euclidean propagation, the \emph{euclideons}.

Motivated by this observation, we extend the one-boundary optimized path integral originally used for state preparation in ref.~\cite{MTW} to the case of two boundaries. We can then ask what linear map this path integral implements between scales.
Using the CFT path integral on a genuinely hyperbolic background as an intermediary, we establish a low-energy correspondence between the optimized path integral and Euclidean MERA.
It is worth noting that this correspondence is independent of the precise form of the various cutoff functions considered here at high momenta.

This identification gives us a new perspective on the tensor network picture of the optimized path integral in ref.~\cite{MTW}.
In particular, it allows us to distinguish more clearly the physical roles of euclideons, disentanglers and isometries in this construction of holographic geometry.
At the same time, we shall explain a point that at first sight seems rather subtle.
If the optimized path integral should correspond to EMERA, why did the authors of ref.~\cite{MTW} also have some success in studying it with ordinary cMERA?
Understanding this point brings out a distinction that we particularly wish to emphasize. When using tensor networks to study holographic geometry, we must carefully distinguish a correspondence at the level of quantum states from one at the level of linear maps.
We hope that this observation will also be useful in further studies of the surface/state correspondence~\cite{Surface,SurfaceCMERA} and of path-integral optimization. In particular, it may prompt a more careful examination of the physical arguments that draw on the cMERA picture in these studies.

The rest of this paper is organized as follows.
Section~\ref{sec:background} reviews the relevant background and elaborates on our motivation.
In \sect{matching} we develop our strategy and implement it explicitly for a free massless scalar field on the infinite line.
Section~\ref{sec:discussion} discusses the physical significance of our results.
Section~\ref{sec:outlook} summarizes our findings and outlines directions for further research.
The appendices give details of calculations concerning several related questions.

%% file: sections/02-background.tex
\section{Background and motivation}\label{sec:background}
\subsection{Background}\label{sec:review}

We first describe the path integral of interest here, optimized by means of a holographic cutoff. Following the original work~\cite{MTW}, we illustrate the mechanism explicitly in the two-dimensional free massless scalar field theory.
The action on a flat Euclidean background is
\begin{equation}\label{eq:flat-action}
 S_0[\phi]=\frac12\int \ud Z\,\ud X
 \left[(\partial_Z\phi)^2+(\partial_X\phi)^2\right].
\end{equation}
It is a standard result of quantum field theory that the path integral over the region $Z\geq Z_0$, with a field configuration $\varphi(X)$ specified at $Z=Z_0$, gives the vacuum wave functional of this CFT,
\begin{equation}\label{eq:vac}
\begin{aligned}
 \Psi_{\mathrm{vac}}[\varphi]
 &\propto\int_{\phi(Z_0,X)=\varphi(X)}\DD\phi\, e^{-S_0[\phi]}\\
 &\propto\exp\left[-\int_{Z_0}^{\infty}\ud Z\int_{\R}\ud k\,
 k^2 e^{-2|k|(Z-Z_0)}|\varphi_k|^2\right],
\end{aligned}
\end{equation}
where
\begin{equation}\label{eq:fourier}
 \varphi_k=\frac{1}{\sqrt{2\pi}}\int_{\R}\ud X\, e^{-ikX}\varphi(X).
\end{equation}

What the authors of ref.~\cite{MTW} noticed in particular was that, owing to the exponential damping factor in eq.~\eqref{eq:vac}, high-momentum modes contribute very little to the on-shell action in regions far from the boundary $Z=Z_0$.
They therefore proposed to optimize the path integral by introducing a momentum cutoff that depends on the depth $Z$.
More explicitly, they inserted into eq.~\eqref{eq:vac} a suitably chosen cutoff function $f$ of the combination $|k|Z$, and studied a wave functional of the form
\begin{equation}\label{eq:emb}
 \displaystyle
 \Psi_{f,Z_0}[\varphi]\propto
 \exp\left[-\int_{Z_0}^{\infty}\ud Z\int_{\R}\ud k\,
 f(|k|Z)k^2e^{-2|k|(Z-Z_0)}|\varphi_k|^2\right].
\end{equation}
This is the path integral construction we wish to revisit.
We shall give explicit forms of $f$ when we come to the calculation below.
The essential idea behind $f$ is the following.
At a given depth $Z$, the main contribution to the original on-shell action comes from modes with $|k|\lesssim 1/Z$.
One may therefore try to simplify, as economically as possible, the contributions of the high-momentum modes with $|k|Z>1$ at each depth $Z$, while still retaining, in a certain sense, the vacuum state prepared by the original path integral~\eqref{eq:vac}.

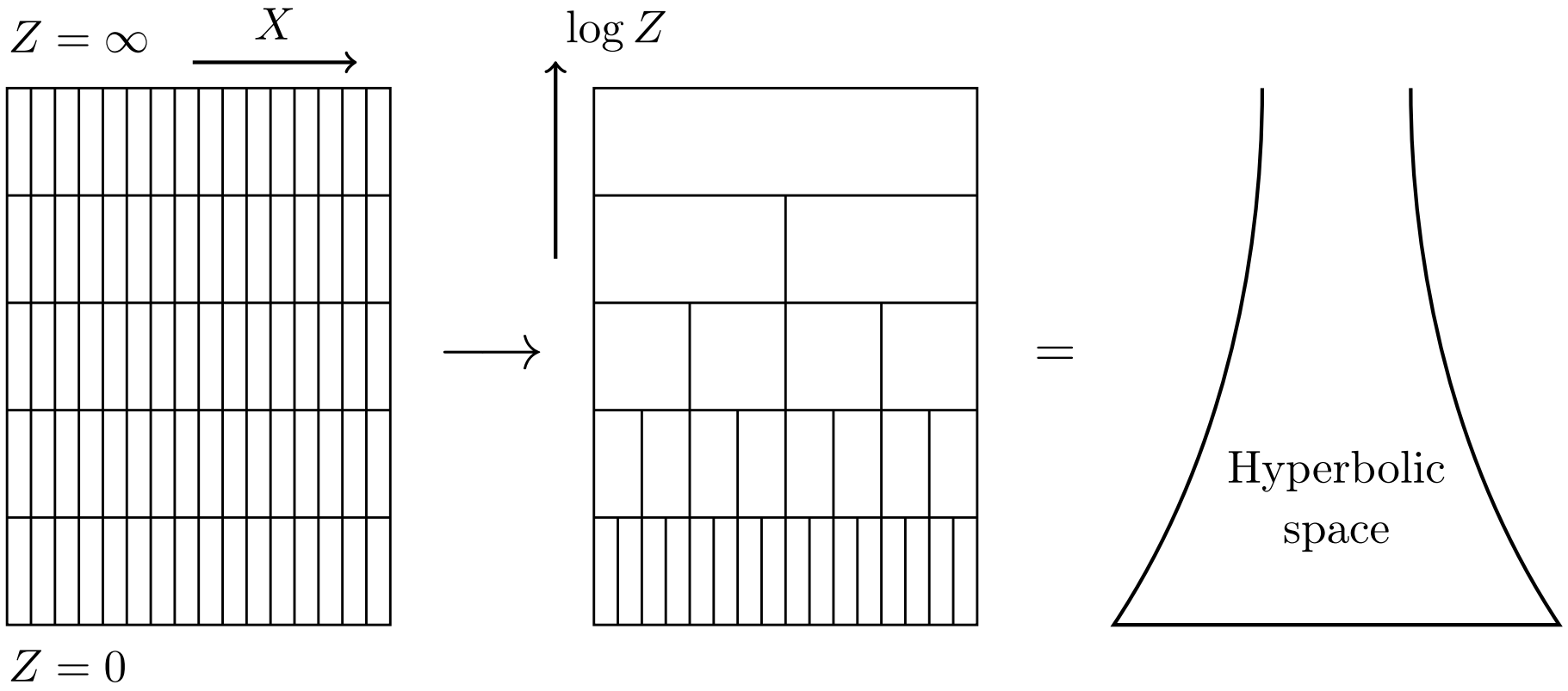
\begin{figure}[tbp]
\centering
\input{figures/discretization}
\caption{Uniform and depth-dependent discretizations of the plane. Equal proper spacing at all depths leads to hyperbolic geometry. Adapted from figure~1 of ref.~\cite{MTW}.}\label{fig:cutoff}
\end{figure}

The authors of ref.~\cite{MTW} went on to argue that this more economical, or optimized, path integral~\eqref{eq:emb} admits precisely a holographic interpretation in terms of hyperbolic geometry.
See \fig{cutoff}. The point is that the net effect of introducing $f$ is equivalent to a nonuniform discretization of the originally flat background. At depth $Z$, the coordinate distance between adjacent points along $X$ is proportional to $Z$.
If we want the physical distance between these points to be independent of $Z$, we need a new background metric such that
\begin{equation}\label{eq:gxx}
 g_{XX}(Z)\propto\frac{1}{Z^2}.
\end{equation}
Requiring in addition that the metric respect the $SL(2,\R)$ symmetry preserving the upper half-plane gives the hyperbolic metric
\begin{equation}\label{eq:hyp1}
 \ud s_{\hyp}^2=R^2\frac{\ud Z^2+\ud X^2}{Z^2}.
\end{equation}
This is precisely the geometry of a constant-time slice of $\mathrm{AdS}_3$.

This observation further led the authors of ref.~\cite{MTW} to relate the optimized path integral~\eqref{eq:emb} to cMERA.
Recall that in the cMERA construction~\cite{Haegeman,Nozaki,MollabashiCMERA,MiyajiBoundaryStates,HungVidalCircle}, the state at scale $u$ is given by the continuous unitary evolution
\begin{equation}\label{eq:cmera}
 \ket{\Psi_M(u)}=\mathcal{P}\exp\left[-i\int_{-\infty}^u\ud s\,\bigl(L+K(s)\bigr)\right]\ket{\Omega},
\end{equation}
where $L$ generates spatial rescalings, $K(s)$ is the entangler and $\ket{\Omega}$ is a reference state with no real-space entanglement.
For the free massless scalar field described above, an explicit calculation in ref.~\cite{MTW} showed that, once the scale parameters $Z_0$ and $u$ are suitably identified,\footnote{The identification is $Z_0=\epsilon e^{-u}$.}
the two families of states prepared by the optimized path integral~\eqref{eq:emb} and by cMERA~\eqref{eq:cmera} have a similar structure.
The low-momentum part has the structure of the CFT vacuum, while the high-momentum part has that of the corresponding reference state.
In light of earlier work relating cMERA to holographic duality~\cite{Nozaki,MollabashiCMERA,MiyajiBoundaryStates,MolinaInformationGeometry}, this comparison lent further support to the holographic geometric interpretation of the optimized path integral~\eqref{eq:emb}.

\subsection{Motivation}\label{sec:motivation}

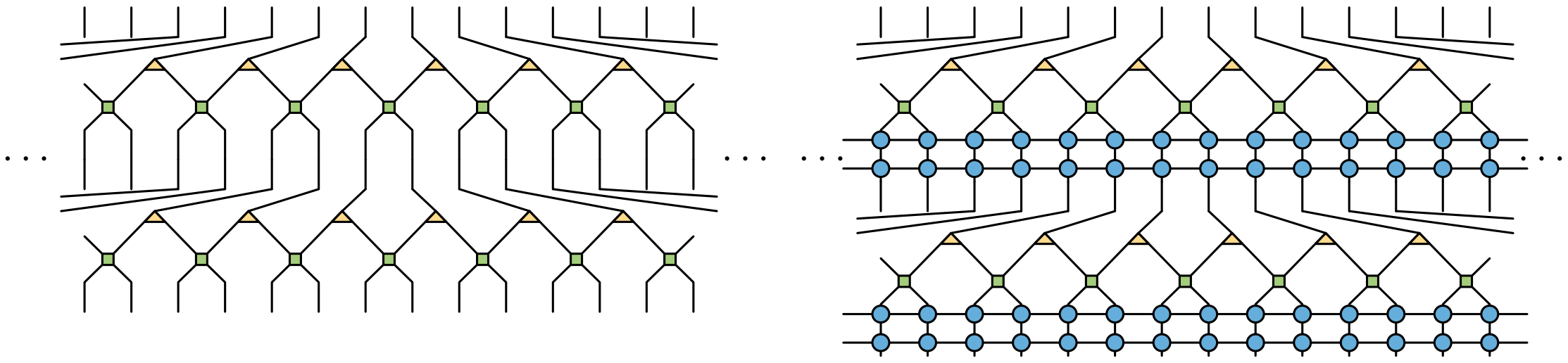
\begin{figure}[tbp]
\centering
\input{figures/networks}
\caption{MERA (left) and EMERA (right) with two rows of euclideons (circles). Squares denote disentanglers and triangles denote isometries. Adapted from figure~12(a,b) of ref.~\cite{MVMERA}.}\label{fig:networks}
\end{figure}

Let us look at \fig{networks}.
Each layer of an ordinary MERA tensor network (left) consists of disentanglers and isometries~\cite{VidalER,VidalMERA,EvenblyVidalTNR,EvenblyVidalTNRMERA}.
The tensor network known as Euclidean MERA (EMERA, right) is defined by inserting between each pair of successive layers of ordinary MERA several rows of tensors that implement Euclidean time evolution~\cite{MVMERA}. Each such tensor is called a euclideon.
Denote an elementary layer of ordinary MERA by $\W$ and the transfer matrix formed by one row of euclideons by $\TrM$.
An elementary layer of EMERA is then
\begin{equation}\label{eq:wplus}
 \W_+=\W\TrM^q,
\end{equation}
where $q$ is the number of rows of euclideons inserted.

Milsted and Vidal made a rather subtle proposal in ref.~\cite{MVMERA}.
In the context of holography, ordinary MERA should be associated with a degenerate, null geometry, while it is Euclidean MERA that actually corresponds to hyperbolic geometry.
They started by examining the linear map $V_{\TN}\colon\HH_1\longrightarrow\HH_2$ implemented by a tensor network between the Hilbert spaces at two different scales, and comparing it with the linear map $V_{\PI}\colon\HH_1\longrightarrow\HH_2$ implemented by a CFT path integral over a geometric region.
If the two have the same matrix elements in an appropriate space of low-energy states, one has grounds for assigning the corresponding geometry to the tensor network.

It is useful to recall the details.
For a system on the infinite line, with the Hilbert spaces identified in such a way that the lattice coordinate unit is kept fixed, ref.~\cite{MVMERA} showed that a coarse-graining layer of ordinary MERA implements the following linear map on the space of low-energy states,
\begin{equation}\label{eq:vmera}
 V_{\MERA}=\W\simeq e^{i\log 2\,D},
\end{equation}
whereas an elementary layer of EMERA implements
\begin{equation}\label{eq:vemera}
 V_{\EMERA}=\W_+\simeq e^{i\log 2\,D}e^{-qH}
 =e^{-\log 2\,(qH-iD)}.
\end{equation}
Here $H$ and $D$ are the Hamiltonian and the dilatation generator of the corresponding CFT, respectively. One row of euclideons implements Euclidean time evolution, $\TrM\simeq e^{-H}$.

On the other hand, on the hyperbolic plane with metric
\begin{equation}\label{eq:hyp2}
 \ud s_{\hyp}^2=R^2\frac{\ud Z^2+\ud X^2}{Z^2},
\end{equation}
ref.~\cite{MVMERA} computed the linear map implemented by the CFT path integral over the strip bounded by $Z=Z_0$ and $Z=2Z_0$.
With the above identification of Hilbert spaces, this map is given by
\begin{equation}\label{eq:vhy}
 \Vhyper=e^{-\log 2\,\left(\frac{R}{\aUV}H-iD\right)},
\end{equation}
where $\aUV$ is the physical distance required between adjacent sites in the same layer when assigning a continuum geometry to the tensor network.
We see that, upon identifying $R=q\aUV$, $\Vhyper$ matches precisely eq.~\eqref{eq:vemera}, rather than eq.~\eqref{eq:vmera}.\footnote{In the absence of Euclidean time evolution, eq.~\eqref{eq:vmera} corresponds instead to a degenerate geometry,
\[
 \ud s_l^2=R^2\frac{\ud X^2}{Z^2},
\]
called a light sheet in ref.~\cite{MVMERA}.}
It is worth adding that in eq.~\eqref{eq:vhy} the boundary at smaller $Z$ is chosen as the input and the one at larger $Z$ as the output.
In other words, the direction of the map here is
\begin{equation}\label{eq:direction}
 \Vhyper\colon\HH_{\UV}\longrightarrow\HH_{\IR}.
\end{equation}
This is also the direction of coarse graining in the tensor network.

We now have two observations.
On the one hand, the optimized path integral with a cutoff reviewed in the preceding subsection admits a hyperbolic geometric interpretation.
On the other hand, according to the analysis of Milsted and Vidal, the counterpart of a CFT path integral on hyperbolic geometry is EMERA rather than ordinary MERA.
It is therefore natural to expect that a closer examination of the linear map implemented by the optimized path integral between scales might point to EMERA rather than ordinary MERA.
This is our main motivation.
Yet we now seem to face a paradox, since ref.~\cite{MTW} has already established a nontrivial correspondence between this optimized path integral and the states of cMERA at different scales.
As we shall see, the two observations are in fact compatible.
Understanding how they can both be true is itself one of the questions we wish to address.

%% file: figures/discretization.tex
\begin{tikzpicture}[x=.92cm,y=.825cm,font=\small,line width=.54pt]
\foreach \s in {0,4.9}{
 \begin{scope}[xshift=\s*.92cm]
  \draw (0,0) rectangle (3.2,5);
  \foreach \j in {1,2,3,4} \draw (0,\j)--(3.2,\j);
 \end{scope}
}
\foreach \i in {1,...,15} \draw (.2*\i,0)--(.2*\i,5);
\foreach \n/\t in {16/0,8/1,4/2,2/3}{
 \pgfmathtruncatemacro{\lastcol}{\n-1}
 \foreach \i in {1,...,\lastcol} \draw (4.9+3.2*\i/\n,\t)--(4.9+3.2*\i/\n,\t+1);
}
\node[anchor=west,inner sep=0pt] at (0,5.48) {$Z=\infty$};
\node[anchor=west,inner sep=0pt] at (0,-.38) {$Z=0$};
\draw[->,thick] (1.55,5.24)--(2.92,5.24) node[midway,above=1pt] {$X$};
\draw[->,thick] (4.58,3.41)--(4.58,5.25) node[above right,inner sep=1.8pt] {$\log Z$};
\node at (4.04,2.5) {\Large$\longrightarrow$};
\node at (8.75,2.5) {\large$=$};
\draw[thick] (10.48,5) .. controls (10.48,3.3) and (10.12,1.48) .. (9.24,0)
 --(12.96,0) .. controls (12.08,1.48) and (11.72,3.3) .. (11.72,5);
\node[align=center,font=\small] at (11.1,1.15) {Hyperbolic\\space};
\end{tikzpicture}

%% file: figures/networks.tex
\begin{tikzpicture}[x=.44cm,y=-.44cm,line width=.58pt,line cap=round,line join=round]
\definecolor{euclideon}{RGB}{101,174,219}
\definecolor{disentangler}{RGB}{164,205,123}
\definecolor{isometry}{RGB}{255,218,140}
\foreach \shift/\rows in {0/0,17/2}{
 \begin{scope}[xshift=\shift*.44cm]
 \foreach \a in {0,1}{
  \begin{scope}[yshift=-\a*1.43cm-\a*\rows*.1034cm]
  \foreach \i in {0,...,13} \draw (\i,0)--(\i,.63);
  \foreach \i/\j/\h in {2/-.50/.79,3/-.50/1.1,4/1.5/1.1,5/3.5/1.1,6/5.5/1.1}{
   \draw (\i,.63)--(\j,\h) (13-\i,.63)--(13-\j,\h);
  }
  \foreach \i in {1,3,...,11}{
   \draw (\i-.5,2.13)--(\i+.5,1.1)--(\i+1.5,2.13);
   \draw[fill=isometry] (\i+.5,1.1)--(\i+.28,1.33)--(\i+.72,1.33)--cycle;
  }
  \draw (0,1.64)--(.5,2.13) (13,1.64)--(12.5,2.13);
  \foreach \i in {0,2,...,12}{
   \draw (\i,3.25)--(\i,2.62)--(\i+.50,2.13)--(\i+1,2.62)--(\i+1,3.25);
   \draw[fill=disentangler] (\i+.38,2.01) rectangle (\i+.62,2.25);
  }
  \ifnum\rows=2
   \foreach \i in {0,...,13} \draw (\i,3.24)--(\i,3.72);
   \foreach \h in {2.83,3.44}{
    \draw (-.8,\h)--(13.8,\h);
    \foreach \i in {0,...,13}{
     \draw[fill=euclideon] (\i,\h) circle (.18);
    }
   }
  \fi
  \end{scope}
 }
 \node at (-1.18,3.25) {$\cdots$};
 \node at (14.18,3.25) {$\cdots$};
 \end{scope}
}
\end{tikzpicture}

%% file: sections/03-matching.tex
\section{Matching the optimized path integral with a tensor network}\label{sec:matching}
\subsection{Formulation of the two path integrals}\label{sec:formulation}

The object originally studied in ref.~\cite{MTW} was a path integral on a half-plane with one boundary. It prepares a quantum state $\Psi_{f,Z_0}[\varphi]$.
Inspired by ref.~\cite{MVMERA} and the preceding works~\cite{MVconformal,MVgeometry}, our first step is to extend this optimized path integral to a strip with two boundaries. It now describes a linear map between two different scales, with kernel $\KK_f[\pU,\pI]$.
To follow closely the prescription for identifying geometries in ref.~\cite{MVMERA}, we shall present alongside it the map corresponding to Euclidean MERA, namely the CFT path integral on a genuinely hyperbolic background.
We introduce a common notation for the discussion that follows.

We shall study two path integrals side by side.
The first is the CFT path integral on a genuinely hyperbolic background,
\begin{equation}\label{eq:hyp3}
 \ud s_{\hyp}^2=\frac{R^2}{Z^2}(\ud Z^2+\ud X^2).
\end{equation}
The second is the path integral obtained by following the idea of optimization in ref.~\cite{MTW} and introducing a cutoff prescription that depends on the depth $Z$ on a flat background,
\begin{equation}\label{eq:flat}
 \ud s_{\mathrm{flat}}^2=\ud Z^2+\ud X^2.
\end{equation}
For both path integrals we take the complete elementary strip
\begin{equation}\label{eq:strip}
 (Z,X)\in[z,2z]\times\R,
\end{equation}
and specify the field configurations at the IR and UV boundaries, respectively, by
\begin{equation}\label{eq:boundaries}
 \begin{aligned}
 \phi(2z,X)&=\pI(X),\\
 \phi(z,X)&=\pU(X).
 \end{aligned}
\end{equation}

It is important to bear in mind that a path integral with two open boundaries describes, in itself, a linear map between the respective Hilbert spaces of two spatial slices,
\begin{equation}\label{eq:strip-map}
 V\colon\HH_{\IR}\longrightarrow\HH_{\UV}.
\end{equation}
To represent it as an operator acting on a single Hilbert space, we must further specify how the field degrees of freedom on one slice are to be put in correspondence with those on the other.
To facilitate a direct comparison of the two path integrals, in what follows we identify the Hilbert spaces at fixed original spatial coordinate $X$. That is, we match the field degrees of freedom at points with the same $X$ on the two boundaries.
We shall use a hat to denote linear maps implemented with this identification in the direction from the IR to the UV.
For the two path integrals above, which share the same boundary field variables and their quantization, we have
\begin{align}
 \KK_{\hyp}[\pU,\pI]&=\mel{\pU}{\Vh}{\pI},\label{eq:khyv}\\
 \KK_f[\pU,\pI]&=\mel{\pU}{\Vf}{\pI}.\label{eq:kfv}
\end{align}
Notice that these two propagation kernels are defined in the same field-configuration representation.
We may therefore choose the very same quantum states and directly compare the matrix elements of the two linear maps between them.

The above identification of Hilbert spaces differs from the one adopted in ref.~\cite{MVMERA} for a system on the infinite line, reviewed in \sect{motivation}.
As we show in \app{identifications}, however, a matching of matrix elements established with one identification continues to hold with the other, provided that the linear map and the states at its two ends are all transformed accordingly.
Our choice of identification for the comparison is thus fully compatible with the prescription of ref.~\cite{MVMERA} for identifying the geometry.

In the next subsection we describe how to use the CFT path integral on a genuinely hyperbolic background to study indirectly the correspondence between the optimized path integral of ref.~\cite{MTW} and Euclidean MERA.
In \sect{explicit} we shall then implement this strategy in the free massless scalar field theory used for the explicit calculations in ref.~\cite{MTW}.

\subsection{A general strategy for low-energy matching}\label{sec:strategy}

\begin{figure}[tbp]
\centering
\input{figures/strategy}
\caption{Our two-step matching strategy. $\Sa$ is a set of CFT states on which we seek to establish a matching of matrix elements between the two continuum path integrals. $\Sb$ is the set of CFT states involved in the low-energy matching of Milsted and Vidal. Using the CFT path integral on a genuinely hyperbolic background as an intermediary, we hope to establish indirectly a correspondence between the optimized path integral and Euclidean MERA. Ideally, $\Sb\subseteq\Sa$, so that the range of the first matching covers the entire range of the second.}\label{fig:strategy}
\end{figure}
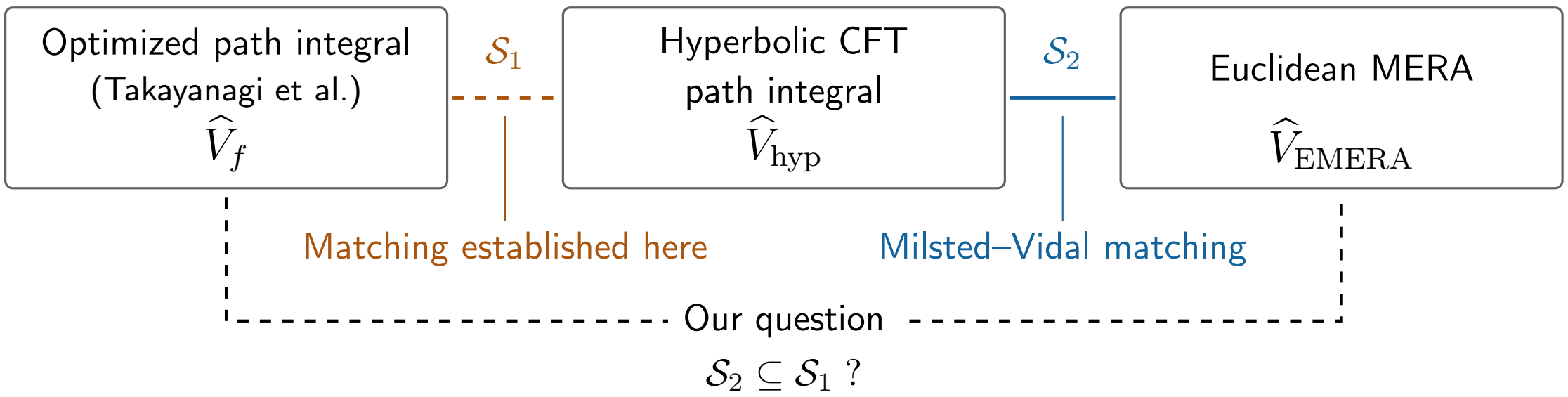

Let us look at \fig{strategy}. It shows both the correspondence we seek to establish and the strategy we shall adopt.
The solid line on the right represents the low-energy correspondence established by Milsted and Vidal, reviewed in \sect{motivation}.
The linear map implemented by one elementary layer of Euclidean MERA can be described by the CFT path integral on the corresponding hyperbolic background.
The question we are really interested in is indicated by the dashed line at the bottom of the figure.
Does the linear map $\Vf$ implemented by the optimized path integral of ref.~\cite{MTW} match the map $\VE$ corresponding to Euclidean MERA in the same physical sense?

To answer this question, we shall make use of the correspondence already established by Milsted and Vidal to turn the problem into one of comparing two continuum path integrals. We shall thus have no need to construct the tensor network corresponding to the optimized path integral directly.

We should first note a difference between the comparisons indicated by the solid line on the right and the dashed line on the left of \fig{strategy}.
In ref.~\cite{MVMERA}, Milsted and Vidal wished to compare the linear maps implemented by a discrete tensor network and a continuum CFT path integral.
Before comparing matrix elements, they therefore had to identify which states of the lattice system correspond to which states of the CFT.
Since the CFT describes the low-energy physics of a critical lattice system, it is naturally between these corresponding low-energy states that they compared the matrix elements of the two linear maps.

For the comparison indicated by the dashed line on the left of \fig{strategy}, there is no such problem of identifying states.
Indeed, recall eqs.~\eqref{eq:khyv} and~\eqref{eq:kfv} of the preceding subsection.
The linear maps $\Vf$ and $\Vh$ implemented by the two path integrals are defined from the outset in the same field-configuration representation.
In principle, then, we may simply choose any two suitable states $\ket{\alpha}$ and $\ket{\beta}$ in the same CFT Hilbert space and compare the matrix elements of the two maps between these states.

To remove overall factors in the path integrals that are independent of the states chosen, the quantities we compare are
\begin{equation}\label{eq:comparison}
 \normab{\Vf}\qquad\text{and}\qquad\normab{\Vh},
\end{equation}
where $\ket{0}$ is the vacuum of the CFT in question. We assume that the matrix elements used for normalization exist and are nonzero.

For the moment, let $\Sa$ denote a set of CFT states such that, for any $\ket{\alpha},\ket{\beta}\in\Sa$,
\begin{equation}\label{eq:match1}
 \normab{\Vf}=\normab{\Vh}.
\end{equation}
On the other hand, let $\Sb$ denote a set of CFT states used, in the geometric identification of ref.~\cite{MVMERA}, to establish the low-energy correspondence between Euclidean MERA and the CFT path integral on the hyperbolic background.
That is, for any $\ket{\alpha},\ket{\beta}\in\Sb$, we have, in the low-energy effective CFT description,
\begin{equation}\label{eq:match2}
 \normab{\Vh}=\normab{\VE}.
\end{equation}
Here $\VE$ is the effective CFT representation of the linear map implemented by an elementary layer of Euclidean MERA, once the low-energy states of the lattice system and of the CFT have been identified.
We use the same identification of Hilbert spaces and the same direction of the map as in the preceding subsection.

Clearly, combining eqs.~\eqref{eq:match1} and~\eqref{eq:match2} gives
\begin{equation}\label{eq:match3}
 \normab{\Vf}=\normab{\VE},
 \qquad \ket{\alpha},\ket{\beta}\in\Sa\cap\Sb.
\end{equation}
What we would ideally like, however, is that
\begin{equation}\label{eq:inclusion}
 \Sb\subseteq\Sa.
\end{equation}
If this is indeed the case, all the low-energy CFT states used to identify Euclidean MERA can also be used to identify the optimized path integral of ref.~\cite{MTW}.
In other words, the matching of matrix elements between the two continuum path integrals would then suffice to support a low-energy correspondence between the optimized path integral and Euclidean MERA.

Our argument will therefore proceed in two steps.
\begin{enumerate}
\item First, we directly compare the linear maps $\Vf$ and $\Vh$ implemented by the two continuum path integrals. We look for a sufficient condition for eq.~\eqref{eq:match1} to hold and thereby determine a set $\Sa$.
\item We then examine whether the set of low-energy states $\Sb$ involved in the geometric identification of Milsted and Vidal is contained in the set $\Sa$ so determined.
\end{enumerate}

It is worth noting that the strategy itself depends neither on the CFT being a free field theory nor on whether the system lives on the infinite line or on a circle of finite circumference.
Of course, how one actually implements the cutoff prescription in the optimized path integral, and how one determines a set $\Sa$ satisfying eq.~\eqref{eq:match1}, depend on the particular field theory under study.

In the next subsection we illustrate this strategy on the infinite line using the free massless scalar field of ref.~\cite{MTW}.

\subsection{Explicit realization in a free scalar field theory}\label{sec:explicit}

We now turn to the implementation of this strategy in a specific field theory.
We choose the free massless scalar field used in the explicit path integral calculations of ref.~\cite{MTW}.

Let us first examine the two path integrals introduced in \sect{formulation}.
For a two-dimensional free massless scalar field on the hyperbolic background~\eqref{eq:hyp3}, we have
\begin{equation}\label{eq:weyl}
 \begin{aligned}
 S_{\hyp}[\phi]
 &=\frac12\int_z^{2z}\ud Z\int_{\R}\ud X\,
 \sqrt{g}\,g^{\mu\nu}\partial_\mu\phi\,\partial_\nu\phi\\
 &=\frac12\int_z^{2z}\ud Z\int_{\R}\ud X\,
 \left[(\partial_Z\phi)^2+(\partial_X\phi)^2\right].
 \end{aligned}
\end{equation}
Here Weyl invariance makes our task particularly simple. The action on the hyperbolic background is exactly the same as on the flat background.
Thus, following the calculation of eq.~\eqref{eq:vac} in \sect{review}, we need only replace the original one-boundary problem by the present two-boundary problem to obtain
\begin{equation}\label{eq:khyp}
 \begin{aligned}
 &\KK_{\hyp}[\pU,\pI]\\
 &\quad=\NN_{\hyp}\exp\biggl\{-\frac12
 \int_z^{2z}\ud Z\int_{\R}\ud k\,
 \left[\left|\partial_Z\pc(Z)\right|^2+k^2\left|\pc(Z)\right|^2\right]\biggr\},
 \end{aligned}
\end{equation}
where $\pc(Z)$ is the Fourier component of the classical free field solution satisfying the two boundary conditions above.
For now we leave aside the zero mode and absorb into $\NN_{\hyp}$ all factors independent of the boundary field configurations, including the contribution of the Weyl anomaly.

We turn next to the second path integral.
Following the prescription reviewed in \sect{review} for passing from eq.~\eqref{eq:vac} to eq.~\eqref{eq:emb}, we introduce the cutoff function $f(|k|Z)$ when evaluating the on-shell action of the free field. This gives
\begin{equation}\label{eq:kf}
 \begin{aligned}
 \KK_f[\pU,\pI]
 &=\NN_f\exp\biggl\{-\frac12
 \int_z^{2z}\ud Z\int_{\R}\ud k\, f(|k|Z)\\
 &\hspace{18mm}\times
 \left[\left|\partial_Z\pc(Z)\right|^2+k^2\left|\pc(Z)\right|^2\right]\biggr\}.
 \end{aligned}
\end{equation}
Notice that, by the Weyl invariance just mentioned, the classical field configurations in eqs.~\eqref{eq:khyp} and~\eqref{eq:kf} are identical.
Consequently, any difference between the two kernels that depends on the boundary field configurations comes entirely from the introduction of $f(|k|Z)$.
More explicitly, we study four cutoff functions. Writing $v=|k|Z$, they all take the form
\begin{equation}\label{eq:cutoffs}
 f(v)=\begin{cases}1,&0\leq v\leq 1,\\ h(v),&v>1,\end{cases}
\end{equation}
where
\begin{equation}\label{eq:tails}
 \begin{aligned}
 h_{\mathrm{hard}}(v)&=0,\\
 h_{\mathrm{exp}}(v)&=\frac12 e^{v-1},\\
 h_{\mathrm{inv}}(v)&=\frac{\beta_1}{v},\\
 h_*(v)&=\frac{1}{v}+\frac{1}{2v^2}.
 \end{aligned}
\end{equation}
The first three cutoff functions were studied in ref.~\cite{MTW}. The last is our own construction, whose motivation and derivation are given in \app{cutoff}.
For the explicit evaluation of the kernels for these four cutoff functions and a detailed comparison with the kernel on the hyperbolic background, see \app{comparison}.
Despite their different forms, all four cutoff functions share the property
\begin{equation}\label{eq:fproperty}
 f(v)=1,\qquad 0\leq v\leq 1.
\end{equation}
Interestingly, as we show below, this property alone allows us to determine a set $\Sa$ of the kind introduced in the preceding subsection, without even having to work out the explicit form of the classical field configuration in eqs.~\eqref{eq:khyp} and~\eqref{eq:kf}.

\input{sections/03a-determining-S1}

\input{sections/03b-low-energy}

%% file: figures/strategy.tex
\begin{tikzpicture}[x=1cm,y=1cm,font=\small\sffamily]
\definecolor{linka}{RGB}{169,85,13}
\definecolor{linkb}{RGB}{19,100,157}
\foreach \x in {0,5.25,10.5}
  \draw[black!62,rounded corners=2pt,line width=.6pt] (\x-2.08,-.85) rectangle (\x+2.08,.85);
\node[align=center] at (0,.28) {Optimized path integral\\[-1pt]\footnotesize (Takayanagi et al.)};
\node[align=center] at (5.25,.28) {Hyperbolic CFT\\path integral};
\node at (10.5,.29) {Euclidean MERA};
\node at (0,-.43) {\large$\Vf$};
\node at (5.25,-.43) {\large$\Vh$};
\node at (10.5,-.43) {\large$\VE$};
\draw[linka,line width=1pt,dashed] (2.13,0)--(3.12,0);
\draw[linkb,line width=1pt] (7.38,0)--(8.37,0);
\node[linka] at (2.625,.42) {$\Sa$};
\node[linkb] at (7.875,.42) {$\Sb$};
\draw[linka] (2.625,-.17)--(2.625,-1.16);
\draw[linkb] (7.875,-.17)--(7.875,-1.16);
\node[linka] at (2.625,-1.42) {Matching established here};
\node[linkb] at (7.875,-1.42) {Milsted--Vidal matching};
\draw[dashed,thick] (0,-.94)--(0,-2.1)--(10.5,-2.1)--(10.5,-.94);
\node[fill=white,inner sep=4pt] at (5.25,-2.1) {Our question};
\node at (5.25,-2.61) {$\Sb\subseteq\Sa\;?$};
\end{tikzpicture}

%% file: sections/03a-determining-S1.tex
\subsubsection{Determining \texorpdfstring{$\Sa$}{S1}}\label{sec:determine}

For the relatively simple theory of a free massless scalar field, let us now explicitly split the momentum integral in each of the kernels~\eqref{eq:khyp} and~\eqref{eq:kf} into two parts according to the condition $0<|k|\leq 1/(2z)$ in eq.~\eqref{eq:momentum} below. We have
\begin{equation}\label{eq:divh}
 \begin{aligned}
 \KK_{\hyp}[\pU,\pI]
 &=\NN_{\hyp}\\
 &\quad\times\exp\biggl\{-\frac12\int_z^{2z}\ud Z
 \int_{0<|k|\leq 1/(2z)}\ud k\,
 \left[|\partial_Z\pc|^2+k^2|\pc|^2\right]\biggr\}\\
 &\quad\times\exp\biggl\{-\frac12\int_z^{2z}\ud Z
 \int_{|k|>1/(2z)}\ud k\,
 \left[|\partial_Z\pc|^2+k^2|\pc|^2\right]\biggr\},
 \end{aligned}
\end{equation}
and
\begin{equation}\label{eq:divf}
 \begin{aligned}
 \KK_f[\pU,\pI]
 &=\NN_f\\
 &\quad\times\exp\biggl\{-\frac12\int_z^{2z}\ud Z
 \int_{0<|k|\leq 1/(2z)}\ud k\,
 \left[|\partial_Z\pc|^2+k^2|\pc|^2\right]\biggr\}\\
 &\quad\times\exp\biggl\{-\frac12\int_z^{2z}\ud Z
 \int_{|k|>1/(2z)}\ud k\,f(|k|Z)\\
 &\hspace{47mm}\times\left[|\partial_Z\pc|^2+k^2|\pc|^2\right]\biggr\}.
 \end{aligned}
\end{equation}
Comparing these expressions, we see that the first exponential factors in the two kernels are indeed identical.
To put this observation to use in matching the matrix elements in eq.~\eqref{eq:match1}, let us first prove a lemma that is particularly useful for a free field.

\medskip
\noindent\textbf{Lemma.}
With the fixed-$X$ identification of Hilbert spaces adopted in \sect{formulation}, decompose the Hilbert space of the free massless scalar field according to condition~\eqref{eq:momentum} as
\begin{equation}\label{eq:hild}
 \HH=\HH_<\otimes\HH_>,
\end{equation}
where $\HH_<$ and $\HH_>$ correspond to the momentum degrees of freedom with $0<|k|\leq 1/(2z)$ and $|k|>1/(2z)$, respectively.
Then the two strip maps described by eqs.~\eqref{eq:divh} and~\eqref{eq:divf} can be written as
\begin{equation}\label{eq:factorization}
 \begin{aligned}
 \Vh&=\NN_{\hyp}\,V_<\otimes V_{\hyp,>},\\
 \Vf&=\NN_f\,V_<\otimes V_{f,>},
 \end{aligned}
\end{equation}
where $V_<$ is a tensor factor common to both propagation maps.

\medskip
\noindent\emph{Proof.}\footnote{For convenience in the following argument, we temporarily work at finite volume with a finite momentum cutoff, still omitting the zero mode.}
First, both eqs.~\eqref{eq:divh} and~\eqref{eq:divf} are defined by path integrals over the elementary strip. They map states on the spatial slice $Z=2z$ to states on the spatial slice $Z=z$,
\begin{equation}\label{eq:two-maps}
 \begin{aligned}
 \Vh&\colon\HH_{\IR}\longrightarrow\HH_{\UV},\\
 \Vf&\colon\HH_{\IR}\longrightarrow\HH_{\UV}.
 \end{aligned}
\end{equation}
On each spatial slice we use the corresponding field-configuration eigenstates as a basis. The completeness relations read
\begin{equation}\label{eq:identities}
 \begin{aligned}
 \mathbb{I}_{\UV}&=\int\DD\pU\,\ket{\pU}\bra{\pU},\\
 \mathbb{I}_{\IR}&=\int\DD\pI\,\ket{\pI}\bra{\pI}.
 \end{aligned}
\end{equation}
Inserting these identities at the output and input ends of the propagation map, respectively, gives
\begin{equation}\label{eq:maps1}
 \begin{aligned}
 \Vf
 &=\mathbb{I}_{\UV}\Vf\,\mathbb{I}_{\IR}\\
 &=\left(\int\DD\pU\,\ket{\pU}\bra{\pU}\right)
 \Vf\left(\int\DD\pI\,\ket{\pI}\bra{\pI}\right)\\
 &=\int\DD\pU\DD\pI\,
 \ket{\pU}\underbrace{\mel{\pU}{\Vf}{\pI}}_{\KK_f[\pU,\pI]}\bra{\pI}.
 \end{aligned}
\end{equation}
Similarly,
\begin{equation}\label{eq:maps2}
 \Vh=\int\DD\pU\DD\pI\,
 \ket{\pU}\KK_{\hyp}[\pU,\pI]\bra{\pI}.
\end{equation}
The integrations in eqs.~\eqref{eq:maps1} and~\eqref{eq:maps2} run over all possible field configurations on the two spatial slices bounding the elementary strip.
Since the field configurations on both slices are described using the same spatial coordinate $X$, we may use the same division of Fourier modes on both slices.
For a field configuration $\varphi(X)$ on either slice, we now divide its Fourier components into two groups, denoted by
\begin{equation}\label{eq:mode-groups}
 \begin{aligned}
 \varphi_<&=\left\{\varphi_k:0<|k|\leq\frac{1}{2z}\right\},\\
 \varphi_>&=\left\{\varphi_k:|k|>\frac{1}{2z}\right\}.
 \end{aligned}
\end{equation}
With the finite regulator in place, the two groups of field-configuration variables contain mutually independent sets of real Fourier degrees of freedom. We can therefore choose an integration measure compatible with the normalization of the field-configuration eigenstates such that
\begin{equation}\label{eq:measure}
 \DD\varphi=\DD\varphi_<\DD\varphi_>.
\end{equation}
Thus the measures in eqs.~\eqref{eq:maps1} and~\eqref{eq:maps2} can immediately be written as
\begin{equation}\label{eq:two-measures}
 \DD\pU\DD\pI
 =\DD\varphi_{\UV,<}\DD\varphi_{\IR,<}
 \DD\varphi_{\UV,>}\DD\varphi_{\IR,>}.
\end{equation}

Let us next examine the integrands in eqs.~\eqref{eq:maps1} and~\eqref{eq:maps2}.
Recall that an intermediate step in evaluating eqs.~\eqref{eq:khyp} and~\eqref{eq:kf} was to determine the classical field configuration.
More explicitly, $\phi^{\cl}(Z,X)$ is obtained by solving the classical equation of motion of the free massless scalar field,
\begin{equation}\label{eq:laplace}
 (\partial_Z^2+\partial_X^2)\phi^{\cl}(Z,X)=0,
\end{equation}
subject to the boundary conditions at the two ends of the elementary strip,
\begin{equation}\label{eq:classical-boundaries}
 \begin{aligned}
 \phi^{\cl}(z,X)&=\pU(X),\\
 \phi^{\cl}(2z,X)&=\pI(X).
 \end{aligned}
\end{equation}
Expanding the classical field configuration and the two boundary field configurations in Fourier modes,\footnote{Here $L$ is the length of the periodic spatial interval used in the regularization. All sums are restricted to the momentum modes retained by the regulator.}
\begin{equation}\label{eq:classical-expansion}
 \begin{aligned}
 \phi^{\cl}(Z,X)&=\frac{1}{\sqrt{L}}\sum_{k\ne 0}\pc(Z)e^{ikX},\\
 \pU(X)&=\frac{1}{\sqrt{L}}\sum_{k\ne 0}\varphi_{\UV,k}e^{ikX},\\
 \pI(X)&=\frac{1}{\sqrt{L}}\sum_{k\ne 0}\varphi_{\IR,k}e^{ikX},
 \end{aligned}
\end{equation}
and substituting into the equation of motion and boundary conditions above, we find
\begin{equation}\label{eq:mode-sums}
 \begin{aligned}
 &\sum_{k\ne 0}\left[\partial_Z^2\pc(Z)-k^2\pc(Z)\right]e^{ikX}=0,\\
 &\sum_{k\ne 0}\pc(z)e^{ikX}=\sum_{k\ne 0}\varphi_{\UV,k}e^{ikX},\\
 &\sum_{k\ne 0}\pc(2z)e^{ikX}=\sum_{k\ne 0}\varphi_{\IR,k}e^{ikX}.
 \end{aligned}
\end{equation}
Orthogonality of the Fourier basis functions then gives
\begin{equation}\label{eq:mode-problem}
 \begin{cases}
 (\partial_Z^2-k^2)\pc(Z)=0,\\
 \pc(z)=\varphi_{\UV,k},\\
 \pc(2z)=\varphi_{\IR,k}.
 \end{cases}
\end{equation}
We see that, for a free field, the original two-boundary problem for the entire classical field configuration $\phi^{\cl}(Z,X)$ reduces to mutually decoupled two-boundary problems for the individual Fourier components.
In fact, solving the above equations explicitly, we obtain
\begin{equation}\label{eq:classical-solution}
 \begin{aligned}
 \pc(Z)&=\frac{\sinh[|k|(2z-Z)]}{\sinh(|k|z)}\varphi_{\UV,k}\\
 &\quad+\frac{\sinh[|k|(Z-z)]}{\sinh(|k|z)}\varphi_{\IR,k},\qquad k\ne 0.
 \end{aligned}
\end{equation}
It is now clear that to evaluate the integrand
\begin{equation}\label{eq:mode-action}
 |\partial_Z\pc(Z)|^2+k^2|\pc(Z)|^2
\end{equation}
that appears when we write out eqs.~\eqref{eq:maps1} and~\eqref{eq:maps2} more explicitly, we need only know the Fourier components $\varphi_{\UV,k}$ and $\varphi_{\IR,k}$ of momentum $k$ in the two boundary field configurations.
Since the cutoff function $f(|k|Z)$ itself is independent of the field configuration, we now see further that in each of the two strip kernels~\eqref{eq:divh} and~\eqref{eq:divf} the first exponential depends only on $\varphi_{\UV,<}$ and $\varphi_{\IR,<}$, while the second depends only on $\varphi_{\UV,>}$ and $\varphi_{\IR,>}$.
Denoting the three exponential factors in eqs.~\eqref{eq:divh} and~\eqref{eq:divf} by $\KK_<$, $\KK_{\hyp,>}$ and $\KK_{f,>}$, respectively, we can thus write these equations as
\begin{equation}\label{eq:kernel-factorization}
 \begin{aligned}
 \KK_{\hyp}[\pU,\pI]&=\NN_{\hyp}\,\KK_<[\varphi_{\UV,<},\varphi_{\IR,<}]\\
 &\quad\times\KK_{\hyp,>}[\varphi_{\UV,>},\varphi_{\IR,>}],\\
 \KK_f[\pU,\pI]&=\NN_f\,\KK_<[\varphi_{\UV,<},\varphi_{\IR,<}]\\
 &\quad\times\KK_{f,>}[\varphi_{\UV,>},\varphi_{\IR,>}].
 \end{aligned}
\end{equation}

Next we show that under the tensor product decomposition~\eqref{eq:hild} of the Hilbert space, the field-configuration eigenstates $\ket{\pU}$ and $\ket{\pI}$ in eqs.~\eqref{eq:maps1} and~\eqref{eq:maps2} have the product form
\begin{equation}\label{eq:field-eigenstate}
 \begin{aligned}
 \ket{\pU}&=\ket{\varphi_{\UV,<}}\otimes\ket{\varphi_{\UV,>}},\\
 \ket{\pI}&=\ket{\varphi_{\IR,<}}\otimes\ket{\varphi_{\IR,>}}.
 \end{aligned}
\end{equation}

\input{sections/03a-field-basis}
\input{sections/03a-matrix-elements}

%% file: sections/03a-field-basis.tex
The following argument applies to the field-configuration eigenstates on either of the two spatial slices, so we temporarily suppress the subscripts UV and IR.
With the fixed-$X$ identification, the Hilbert spaces of both slices can be represented by the same free field Hilbert space $\HH$.
We use Euclidean coordinates with dimensions of length and normalize the Hamiltonian by $\hbar v$, where $v$ is the wave speed of the free field.
In this convention the Hamiltonian of the free massless scalar field is
\begin{equation}\label{eq:HX}
 H_X=\frac12\int\ud X\left[\hp(X)^2+\bigl(\partial_X\hf(X)\bigr)^2\right].
\end{equation}
In the occupation-number representation, after subtraction of the vacuum energy, we have
\begin{equation}\label{eq:number-hamiltonian}
 H_X-E_{0,X}=\sum_{k\ne 0}|k|\,a_k^\dagger a_k.
\end{equation}
A complete orthonormal basis for the free field is
\begin{equation}\label{eq:number-basis}
 \ket{\{n_k\}}=\bigotimes_{k\ne 0}\ket{n_k}_k,
\end{equation}
where $\ket{n_k}_k$ denotes the state with $n_k$ particle excitations in the mode of momentum $k$.
According to condition~\eqref{eq:momentum}, we can write the Hilbert space of the free field as
\begin{equation}\label{eq:hilbert-product}
 \HH=\HH_<\otimes\HH_>,
\end{equation}
where
\begin{equation}\label{eq:mode-spaces}
 \begin{aligned}
 \HH_<&=\bigotimes_{0<|k|\leq 1/(2z)}\HH_k,\\
 \HH_>&=\bigotimes_{|k|>1/(2z)}\HH_k,
 \end{aligned}
\end{equation}
and $\HH_k$ is the Hilbert space spanned by the number eigenstates $\ket{n_k}_k$.
This is precisely what is meant by eq.~\eqref{eq:hild} in the statement of the lemma.

Let us now turn to a field-configuration eigenstate $\ket{\varphi}$.
By definition, it satisfies the eigenvalue equation
\begin{equation}\label{eq:field-eigenvalue}
 \hf(X)\ket{\varphi}=\varphi(X)\ket{\varphi},\qquad\forall X.
\end{equation}
Fourier expanding the field operator and the field configuration on the two sides gives
\begin{equation}\label{eq:fourier-eigenvalue}
 \sum_{k\ne 0}e^{ikX}\hf_k\ket{\varphi}
 =\sum_{k\ne 0}e^{ikX}\varphi_k\ket{\varphi},
\end{equation}
and hence
\begin{equation}\label{eq:one-mode-eigenvalue}
 \hf_k\ket{\varphi}=\varphi_k\ket{\varphi},\qquad\forall k\ne 0.
\end{equation}
Using the free field relation between the Fourier components of the field operator and the creation and annihilation operators,
\begin{equation}\label{eq:field-oscillators}
 \hf_k=\frac{a_k+a_{-k}^\dagger}{\sqrt{2|k|}},
\end{equation}
we can write the eigenvalue equations as
\begin{equation}\label{eq:joint-eigenvalue}
 \frac{a_k+a_{-k}^\dagger}{\sqrt{2|k|}}\ket{\varphi}
 =\varphi_k\ket{\varphi},\qquad\forall k\ne 0.
\end{equation}
Notice that under the tensor product decomposition of the Hilbert space above, for $k$ satisfying condition~\eqref{eq:momentum}, both $a_k$ and $a_{-k}^\dagger$ act only on $\HH_<$, while for all other $k$ both act only on $\HH_>$.
We may therefore first solve the following two sets of eigenvalue equations separately in the two Hilbert spaces,
\begin{equation}\label{eq:separate-eigenvalues}
 \begin{aligned}
 \frac{a_k+a_{-k}^\dagger}{\sqrt{2|k|}}\ket{\varphi_<}
 &=\varphi_k\ket{\varphi_<},&\qquad 0<|k|&\leq\frac{1}{2z},\\
 \frac{a_k+a_{-k}^\dagger}{\sqrt{2|k|}}\ket{\varphi_>}
 &=\varphi_k\ket{\varphi_>},& |k|&>\frac{1}{2z}.
 \end{aligned}
\end{equation}
The resulting product $\ket{\varphi_<}\otimes\ket{\varphi_>}$ satisfies exactly the full set of original eigenvalue equations.
Indeed, for $k$ satisfying condition~\eqref{eq:momentum}, we have
\begin{equation}\label{eq:low-eigenvalue}
 \begin{aligned}
 \hf_k\bigl(\ket{\varphi_<}\otimes\ket{\varphi_>}\bigr)
 &=\left(\frac{a_k+a_{-k}^\dagger}{\sqrt{2|k|}}\ket{\varphi_<}\right)
 \otimes\ket{\varphi_>}\\
 &=\varphi_k\bigl(\ket{\varphi_<}\otimes\ket{\varphi_>}\bigr),
 \end{aligned}
\end{equation}
while for all other $k$ we have
\begin{equation}\label{eq:high-eigenvalue}
 \begin{aligned}
 \hf_k\bigl(\ket{\varphi_<}\otimes\ket{\varphi_>}\bigr)
 &=\ket{\varphi_<}\otimes
 \left(\frac{a_k+a_{-k}^\dagger}{\sqrt{2|k|}}\ket{\varphi_>}\right)\\
 &=\varphi_k\bigl(\ket{\varphi_<}\otimes\ket{\varphi_>}\bigr).
 \end{aligned}
\end{equation}
Since the full set of independent real field-configuration variables completely specifies a generalized field-configuration eigenstate, with compatible normalization and phase conventions we have
\begin{equation}\label{eq:product-eigenstate}
 \ket{\varphi}=\ket{\varphi_<}\otimes\ket{\varphi_>}.
\end{equation}
Applying this result to the field-configuration eigenstates on the two spatial slices bounding the elementary strip gives eq.~\eqref{eq:field-eigenstate}.

Substituting both eq.~\eqref{eq:kernel-factorization} and eq.~\eqref{eq:field-eigenstate} into eqs.~\eqref{eq:maps1} and~\eqref{eq:maps2}, we now obtain
\begin{equation}\label{eq:expanded-f}
 \begin{aligned}
 \Vf
 &=\int\DD\pU\DD\pI\,\ket{\pU}\KK_f[\pU,\pI]\bra{\pI}\\
 &=\NN_f\int\DD\varphi_{\UV,<}\DD\varphi_{\IR,<}
 \DD\varphi_{\UV,>}\DD\varphi_{\IR,>}\\
 &\qquad\times\bigl(\ket{\varphi_{\UV,<}}\otimes\ket{\varphi_{\UV,>}}\bigr)\\
 &\qquad\times\KK_<[\varphi_{\UV,<},\varphi_{\IR,<}]
 \KK_{f,>}[\varphi_{\UV,>},\varphi_{\IR,>}]\\
 &\qquad\times\bigl(\bra{\varphi_{\IR,<}}\otimes\bra{\varphi_{\IR,>}}\bigr)\\
 &=\NN_f\biggl(\int\DD\varphi_{\UV,<}\DD\varphi_{\IR,<}\\
 &\hspace{19mm}\times\ket{\varphi_{\UV,<}}
 \KK_<[\varphi_{\UV,<},\varphi_{\IR,<}]\bra{\varphi_{\IR,<}}\biggr)\\
 &\quad\otimes\biggl(\int\DD\varphi_{\UV,>}\DD\varphi_{\IR,>}\\
 &\hspace{19mm}\times\ket{\varphi_{\UV,>}}
 \KK_{f,>}[\varphi_{\UV,>},\varphi_{\IR,>}]\bra{\varphi_{\IR,>}}\biggr),
 \end{aligned}
\end{equation}
and
\begin{equation}\label{eq:expanded-hyp}
 \begin{aligned}
 \Vh
 &=\int\DD\pU\DD\pI\,\ket{\pU}\KK_{\hyp}[\pU,\pI]\bra{\pI}\\
 &=\NN_{\hyp}\biggl(\int\DD\varphi_{\UV,<}\DD\varphi_{\IR,<}\\
 &\hspace{19mm}\times\ket{\varphi_{\UV,<}}
 \KK_<[\varphi_{\UV,<},\varphi_{\IR,<}]\bra{\varphi_{\IR,<}}\biggr)\\
 &\quad\otimes\biggl(\int\DD\varphi_{\UV,>}\DD\varphi_{\IR,>}\\
 &\hspace{19mm}\times\ket{\varphi_{\UV,>}}
 \KK_{\hyp,>}[\varphi_{\UV,>},\varphi_{\IR,>}]\bra{\varphi_{\IR,>}}\biggr).
 \end{aligned}
\end{equation}
Denoting the propagation maps defined by the three distinct integrals above by $V_<$, $V_{f,>}$ and $V_{\hyp,>}$, respectively, we have
\begin{equation}\label{eq:factorization-proved}
 \begin{aligned}
 \Vh&=\NN_{\hyp}\,V_<\otimes V_{\hyp,>},\\
 \Vf&=\NN_f\,V_<\otimes V_{f,>}.
 \end{aligned}
\end{equation}
This is precisely eq.~\eqref{eq:factorization}, as we wished to show.\footnote{For prescriptions such as the hard cutoff, which may fail to define a bounded operator on the entire Hilbert space, the integral expressions above and their tensor product decompositions are to be understood in the first instance in the sense of suitable matrix elements.}\hfill$\square$

%% file: sections/03a-matrix-elements.tex
\medskip
Let us now use this lemma to match the matrix elements in eq.~\eqref{eq:match1}.
Recall that the free field vacuum is
\begin{equation}\label{eq:vacuum-product}
 \ket{0}=\bigotimes_{k\ne 0}\ket{0}_k.
\end{equation}
With the above tensor product decomposition of the Hilbert space, write
\begin{equation}\label{eq:vacuum-sectors}
 \begin{aligned}
 \ket{0_<}&=\bigotimes_{0<|k|\leq 1/(2z)}\ket{0}_k,\\
 \ket{0_>}&=\bigotimes_{|k|>1/(2z)}\ket{0}_k.
 \end{aligned}
\end{equation}
The free field vacuum can then be written as
\begin{equation}\label{eq:vacuum-factorized}
 \ket{0}=\ket{0_<}\otimes\ket{0_>}.
\end{equation}
To make use of eq.~\eqref{eq:factorization}, let us start with two quantum states of the product form
\begin{equation}\label{eq:arbitrary-product}
 \begin{aligned}
 \ket{\alpha}&=\ket{\alpha_<}\otimes\ket{\alpha_>},\\
 \ket{\beta}&=\ket{\beta_<}\otimes\ket{\beta_>}.
 \end{aligned}
\end{equation}
Here, with our earlier identification of Hilbert spaces, $\ket{\alpha}$ and $\ket{\beta}$ enter the matrix elements as states at the UV and IR ends of the elementary strip, respectively.

For two such states, the two normalized matrix elements in eq.~\eqref{eq:comparison} are
\begin{equation}\label{eq:ratio-hyp}
 \begin{aligned}
 \normab{\Vh}
 &=\frac{\mel{\alpha_<}{V_<}{\beta_<}\mel{\alpha_>}{V_{\hyp,>}}{\beta_>}}
 {\mel{0_<}{V_<}{0_<}\mel{0_>}{V_{\hyp,>}}{0_>}}\\
 &=\frac{\mel{\alpha_<}{V_<}{\beta_<}}{\mel{0_<}{V_<}{0_<}}
 \times\frac{\mel{\alpha_>}{V_{\hyp,>}}{\beta_>}}{\mel{0_>}{V_{\hyp,>}}{0_>}},
 \end{aligned}
\end{equation}
and
\begin{equation}\label{eq:ratio-f}
 \begin{aligned}
 \normab{\Vf}
 &=\frac{\mel{\alpha_<}{V_<}{\beta_<}\mel{\alpha_>}{V_{f,>}}{\beta_>}}
 {\mel{0_<}{V_<}{0_<}\mel{0_>}{V_{f,>}}{0_>}}\\
 &=\frac{\mel{\alpha_<}{V_<}{\beta_<}}{\mel{0_<}{V_<}{0_<}}
 \times\frac{\mel{\alpha_>}{V_{f,>}}{\beta_>}}{\mel{0_>}{V_{f,>}}{0_>}},
 \end{aligned}
\end{equation}
where we assume that the corresponding vacuum matrix elements used for normalization exist and are nonzero.

We can now see the use of the lemma.
Looking at these two expressions, we see that however we choose $\ket{\alpha_<}$ and $\ket{\beta_<}$, the first factor is always the same in the two normalized matrix elements.
As for the second factor, although we do not yet know just how $V_{\hyp,>}$ and $V_{f,>}$ differ, it suffices to choose
\begin{equation}\label{eq:vacuum-choice}
 \ket{\alpha_>}=\ket{\beta_>}=\ket{0_>}
\end{equation}
to make this factor equal to $1$ in both expressions.
Thus, for any two states of the form
\begin{equation}\label{eq:restricted-states}
 \begin{aligned}
 \ket{\alpha}&=\ket{\alpha_<}\otimes\ket{0_>},\\
 \ket{\beta}&=\ket{\beta_<}\otimes\ket{0_>},
 \end{aligned}
\end{equation}
we have
\begin{equation}\label{eq:reduced-ratio}
 \begin{aligned}
 \normab{\Vh}
 &=\frac{\mel{\alpha_<}{V_<}{\beta_<}}{\mel{0_<}{V_<}{0_<}}\\
 &=\normab{\Vf}.
 \end{aligned}
\end{equation}

Let us see just what this choice of states means in the occupation-number description of the free field.
Recalling the definition of $\ket{0_>}$, we can write any state of the above form as
\begin{equation}\label{eq:number-expansion}
 \begin{aligned}
 \ket{\psi}&=\ket{\psi_<}\otimes\ket{0_>}\\
 &=\left(\sum_{\{n_k\}_<}c_{\{n_k\}_<}
 \bigotimes_{0<|k|\leq 1/(2z)}\ket{n_k}_k\right)
 \otimes\left(\bigotimes_{|k|>1/(2z)}\ket{0}_k\right),
 \end{aligned}
\end{equation}
where the expansion coefficients $c_{\{n_k\}_<}$ can be chosen arbitrarily, subject only to normalization of the state.
In other words, we allow arbitrary particle excitations in the momentum modes satisfying condition~\eqref{eq:momentum}, as well as arbitrary normalized superpositions of these excitations.
The sole restriction is that there be no particle excitations in any of the remaining modes.

We may therefore take the set $\Sa$ in \fig{strategy} to be
\begin{equation}\label{eq:S1}
 \Sa=\left\{\ket{\psi_<}\otimes\ket{0_>}\,\middle|\,
 \ket{\psi_<}\in\HH_<,\quad\braket{\psi_<}{\psi_<}=1\right\}.
\end{equation}
For any $\ket{\alpha},\ket{\beta}\in\Sa$, we have\footnote{For the cutoff prescriptions mentioned earlier that may fail to define bounded operators, the normalized matrix elements above ultimately reduce to those of free Euclidean propagation unmodified by the cutoff.
Thus, at finite regulator, the relation between matrix elements extends by continuity from finite linear combinations of occupation-number basis vectors to all states in the set~\eqref{eq:S1}.
When the regulator is removed, the matching continues to hold whenever the corresponding normalized matrix elements have limits.}
\begin{equation}\label{eq:freematch}
 \normab{\Vf}=\normab{\Vh}.
\end{equation}

It is worth noting that in determining $\Sa$ we have neither imposed a bound on the total excitation energy of the states nor used the specific form of $f(v)$ for $v>1$.
What makes the matching possible is precisely the independence of the different momentum degrees of freedom of the free field, together with the common property~\eqref{eq:fproperty} of the cutoff functions.
In any event, we have now determined a set $\Sa$ satisfying the matching relation~\eqref{eq:match1}.
We can turn to the question of whether it contains the CFT states involved in the low-energy matching of Milsted and Vidal.

%% file: sections/03b-low-energy.tex
\subsubsection{Matching the optimized path integral with Euclidean MERA}\label{sec:low-energy}

We shall now argue that, by the criterion for identifying geometries adopted by Milsted and Vidal~\cite{MVMERA} (see also ref.~\cite{MVgeometry}), the optimized path integral of ref.~\cite{MTW} matches Euclidean MERA to exactly the same accuracy as the CFT path integral on a genuinely hyperbolic background does.
More precisely, for any two CFT states $\ket{\alpha},\ket{\beta}\in\Sb$ involved in the correspondence established in ref.~\cite{MVMERA} between Euclidean MERA and the CFT path integral on the hyperbolic background, we shall establish the exact equality
\begin{equation}\label{eq:equal-accuracy}
 \begin{aligned}
 &\normab{\VE}-\normab{\Vf}\\
 &\qquad=\normab{\VE}-\normab{\Vh}.
 \end{aligned}
\end{equation}
That is, whatever the accuracy of the original correspondence between Euclidean MERA and the CFT path integral on the hyperbolic background in ref.~\cite{MVMERA}, replacing the latter by the optimized path integral of ref.~\cite{MTW} introduces no additional discrepancy.
In other words, the normalized matrix elements examined within this range in the geometric identification of Milsted and Vidal cannot by themselves distinguish the two continuum path integrals.
Thus, if we accept that Euclidean MERA matches the CFT path integral on the hyperbolic background in the sense of ref.~\cite{MVMERA}, we must also accept that it matches the optimized path integral of ref.~\cite{MTW} equally well in precisely the same sense.
On the other hand, as reviewed in \sect{motivation}, ordinary MERA corresponds to a CFT path integral with quite different properties, both in its geometry and in the map it implements.
In the above sense of matching linear maps, then, the counterpart of the optimized path integral of ref.~\cite{MTW} should be Euclidean MERA rather than ordinary MERA (see \sect{why-emera} for further discussion of this last point).

Let us explain in detail why eq.~\eqref{eq:equal-accuracy} holds.
The starting point of ref.~\cite{MVMERA} is to view the linear map $V_{\TN}$ implemented by a tensor network as a discrete realization of the linear map $V_{\PI}$ implemented by the CFT path integral on a candidate geometry.
What makes it possible to match their matrix elements in the first place is a correspondence between the low-energy states of a discrete critical lattice system and those of a continuum conformal field theory.\footnote{Because the low-energy spectrum of a critical lattice system on the infinite line is difficult to treat numerically, the authors of ref.~\cite{MVMERA} in fact first examined the matching in a finite periodic system.
In that case the map implemented by one elementary layer of the tensor network is $V_{\TN}\colon\HH^{(N)}\longrightarrow\HH^{(N/2)}$, where $\HH^{(N)}$ and $\HH^{(N/2)}$ are the Hilbert spaces of periodic lattices with $N$ and $N/2$ sites, respectively.
One then examines the low-energy spectra of the Hamiltonians of the two lattice systems,
\[
 \begin{aligned}
 H^{(N)}\ket{\phi_\alpha^{(N)}}&=E_\alpha^{(N)}\ket{\phi_\alpha^{(N)}},\\
 H^{(N/2)}\ket{\phi_\alpha^{(N/2)}}&=E_\alpha^{(N/2)}\ket{\phi_\alpha^{(N/2)}}.
 \end{aligned}
\]
Using the low-energy correspondence between the critical lattice system and the CFT, together with information about energies, momenta and the structure of conformal towers~\cite{CardySize,KooSaleur}, they could identify, in the two low-energy spectra, the states corresponding to the same CFT state,
\[
 \ket{\phi_\alpha^{(N)}}\longleftrightarrow
 \ket{\phi_\alpha^{\CFT}}\longleftrightarrow\ket{\phi_\alpha^{(N/2)}}.
\]
Only with such an identification can one compare the matrix element $\mel{\phi_\beta^{(N/2)}}{V_{\TN}}{\phi_\alpha^{(N)}}$ of the map implemented by the tensor network with the corresponding matrix element $\mel{\phi_{\beta,2}^{\CFT}}{V_{\PI}}{\phi_{\alpha,1}^{\CFT}}$ of the map implemented by the CFT path integral on the candidate geometry.
Here $\ket{\phi_{\alpha,1}^{\CFT}}$ and $\ket{\phi_{\beta,2}^{\CFT}}$ denote the CFT states on the input and output spatial slices of the candidate geometry that correspond to the respective lattice states.}
Thus, in the geometric identification of ref.~\cite{MVMERA}, matching a discrete tensor network to a continuum CFT path integral does not require that their linear maps have identical matrix elements throughout the CFT Hilbert space.
The matrix elements of interest are those between low-energy states of the effective CFT for which the effects of the lattice UV cutoff can safely be neglected.

To make this low-energy criterion concrete for the free massless scalar field studied here, we turn to a simple lattice realization of the theory. This will also avoid ambiguities due to different normalizations of the Hamiltonian when we compare scales below.
Take an infinite chain of harmonic oscillators along $X$, with sites at $X_j=ja$, masses $m$ and springs of force constant $\kappa$ connecting neighboring masses.
Its dispersion relation is
\begin{equation}\label{eq:dispersion}
 \omega_a(k)=2\sqrt{\frac{\kappa}{m}}\left|\sin\frac{ka}{2}\right|
 =\frac{2v}{a}\left|\sin\frac{ka}{2}\right|,
\end{equation}
where $v:=a\sqrt{\kappa/m}$. The corresponding continuum free field has dispersion relation
\begin{equation}\label{eq:dispersion-cft}
 \omega_{\CFT}(k)=v|k|.
\end{equation}
Their relative discrepancy,
\begin{equation}\label{eq:relative-dispersion}
 \begin{aligned}
 1-\frac{\omega_a(k)}{\omega_{\CFT}(k)}
 &=1-\frac{\sin(|k|a/2)}{|k|a/2}\\
 &=\frac{(ka)^2}{24}+O\bigl((ka)^4\bigr),
 \end{aligned}
\end{equation}
therefore depends only on the dimensionless variable $ka$, independently of the value of $v$.
Thus, for this lattice system the Fourier modes of interest in the usual effective continuum field theory satisfy
\begin{equation}\label{eq:long-wavelength}
 |k|a\ll 1.
\end{equation}

Let us see what the long-wavelength criterion~\eqref{eq:long-wavelength} means at different coarse-graining depths $Z$ in the Euclidean MERA picture of Milsted and Vidal.
Denote the separation in the $X$ coordinate between two adjacent sites of the lattice system at depth $Z$ by
\begin{equation}\label{eq:coordinate-spacing}
 \dxM(Z):=X_{j+1}(Z)-X_j(Z).
\end{equation}
For this lattice system eq.~\eqref{eq:long-wavelength} becomes
\begin{equation}\label{eq:long2}
 |k|\dxM(Z)\ll 1.
\end{equation}
The point is that $\dxM(Z)$ depends on the depth.
To see this, note that according to Rule~2 of ref.~\cite{MVMERA}, the lattices at all layers of Euclidean MERA have the same proper lattice spacing $\aUV$ in the hyperbolic geometry assigned to the network.
By the hyperbolic metric~\eqref{eq:hyp3}, this means that
\begin{equation}\label{eq:proper-spacing}
 \aUV=\int_{X_j(Z)}^{X_{j+1}(Z)}\frac{R}{Z}\,\ud X
 =\frac{R}{Z}\dxM(Z).
\end{equation}
Combining this with the geometric constraint $R=q\aUV$ introduced in \sect{motivation},\footnote{$R$ is the curvature radius of the corresponding hyperbolic plane and $q$ is the number of rows of euclideons in each elementary layer of Euclidean MERA.}
we obtain
\begin{equation}\label{eq:spacingM}
 \dxM(Z)=\frac{Z}{q}.
\end{equation}

In what follows we study the simplest nontrivial Euclidean MERA, namely $q=1$.
For the complete elementary strip $z\leq Z\leq 2z$ of interest here, we then simply have, at the two ends of the elementary layer,
\begin{equation}\label{eq:end-spacings}
 \dxM(z)=z,\qquad\dxM(2z)=2z.
\end{equation}
Thus the Fourier modes simultaneously in the long-wavelength regime of both lattice systems satisfy
\begin{equation}\label{eq:both-long}
 |k|z\ll 1,\qquad |k|\,2z\ll 1,
\end{equation}
or
\begin{equation}\label{eq:EMERA-long-wavelength}
 |k|\ll\frac{1}{2z}.
\end{equation}

Let us now look back at the set $\Sa$ in eq.~\eqref{eq:S1}.
Recall in particular the choice we made in determining $\Sa$,
\begin{equation}\label{eq:recall-choice}
 \ket{\alpha_>}=\ket{\beta_>}=\ket{0_>}.
\end{equation}
In other words, to make the normalized matrix elements of the two continuum path integrals exactly equal, we restricted the states entering the matrix elements to those with no particle excitations in modes with
\begin{equation}\label{eq:excluded}
 |k|>\frac{1}{2z}.
\end{equation}
We are now in a position to appreciate why this restriction is reasonable for the physical question that Milsted and Vidal were interested in.
First, comparing eqs.~\eqref{eq:EMERA-long-wavelength} and~\eqref{eq:momentum}, we see that the range of momentum modes in which we allowed excitations when determining $\Sa$,
\begin{equation}\label{eq:momentum}
 0<|k|\leq\frac{1}{2z},
\end{equation}
amply covers the common long-wavelength regime of the lattice systems at the two ends of an elementary layer of Euclidean MERA,
\begin{equation}\label{eq:common-long}
 0<|k|\ll\frac{1}{2z}.
\end{equation}
In other words, the modes that we excluded were already well outside the usual long-wavelength regime relevant to the geometric identification of Milsted and Vidal.

This also has a very clear physical meaning in terms of the free field spectrum.
With our earlier convention for normalizing the Hamiltonian, creating one particle in the mode of momentum $k$ increases the energy by
\begin{equation}\label{eq:particle-energy}
 \varepsilon_{k,X}=\frac{\hbar\omega_{\CFT}(k)}{\hbar v}=|k|.
\end{equation}
Thus, if we create even a single particle in any of the modes we excluded, the contribution of this particle alone already satisfies
\begin{equation}\label{eq:energy-bound}
 \varepsilon_{k,X}=|k|>\frac{1}{2z}.
\end{equation}
Since all other particle excitations contribute nonnegative energies, the total excitation energy of a number eigenstate containing such a particle must also exceed $1/(2z)$.
We see, then, that by fixing the high-momentum part to the vacuum $\ket{0_>}$ we have in fact retained all energy eigenstates in the excitation energy range
\begin{equation}\label{eq:spectral-window}
 0\leq E_X\leq\frac{1}{2z}
\end{equation}
and all their normalized superpositions.
This range is even wider than the usual low-energy spectral range $E_X\ll 1/(2z)$ corresponding to eq.~\eqref{eq:EMERA-long-wavelength}.
Indeed, recall that in defining $\Sa$ we restricted the modes that could be excited but placed no restriction on the occupation numbers of those modes.
It follows from the free field excitation spectrum
\begin{equation}\label{eq:excitation-spectrum}
 E_{\{n_k\},X}=\sum_{k\ne 0}|k|n_k
\end{equation}
that even if we excite only low-momentum modes, we can obtain states of arbitrarily high total excitation energy simply by increasing the number of particles.
These states still belong to $\Sa$.

\begin{figure}[tbp]
\centering
\input{figures/sets}
\caption{Inclusion of the usual low-energy spectral range relevant to the geometric identification of Milsted and Vidal in the range of exact matching obtained here ($q=1$).}\label{fig:sets}
\end{figure}
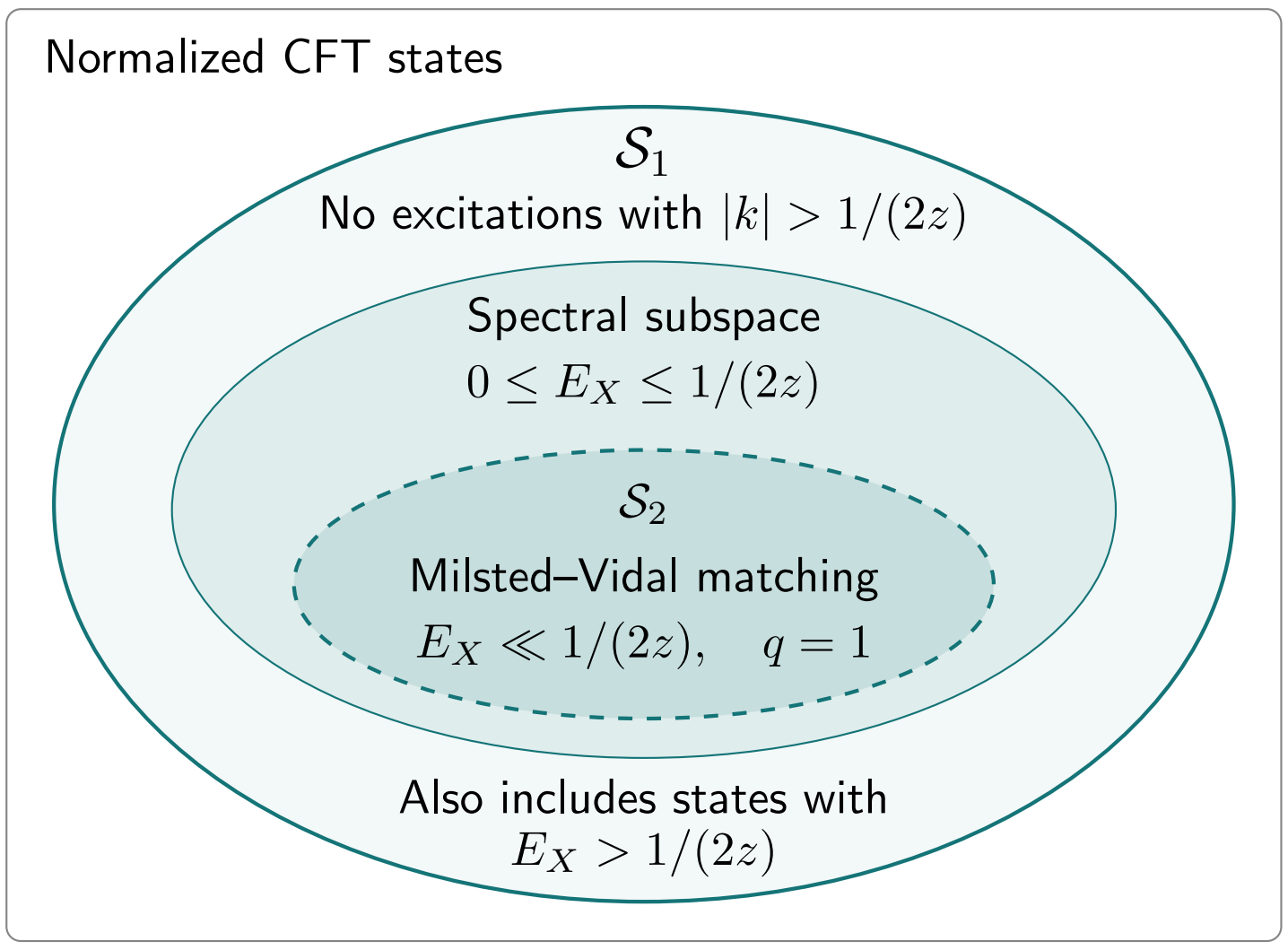

Thus the set $\Sa$ determined above retains all the states needed for the usual low-energy matching of Milsted and Vidal, and also contains many states outside this low-energy range.
Figure~\ref{fig:sets} illustrates the inclusion.

We have thus established the inclusion sought in \sect{strategy},
\begin{equation}\label{eq:inclusion-proved}
 \Sb\subseteq\Sa.
\end{equation}
The exact matching relation~\eqref{eq:freematch} now immediately implies eq.~\eqref{eq:equal-accuracy}.

%% file: figures/sets.tex
\begin{tikzpicture}[x=1cm,y=1cm,font=\small\sffamily]
\definecolor{tealset}{RGB}{20,116,119}
\draw[black!48,rounded corners=3pt] (-4.7,-3.22) rectangle (4.7,3.65);
\node[anchor=west] at (-4.56,3.31) {Normalized CFT states};
\draw[tealset,thick,fill=tealset!5] (0,0) ellipse (4.35cm and 2.93cm);
\draw[tealset,fill=tealset!13] (0,-.04) ellipse (3.48cm and 1.83cm);
\draw[tealset,dashed,thick,fill=tealset!24] (0,-.59) ellipse (2.58cm and .99cm);
\node at (0,2.60) {\large$\Sa$};
\node at (0,2.12) {No excitations with $|k|>1/(2z)$};
\node at (0,1.37) {Spectral subspace};
\node at (0,.88) {$0\leq E_X\leq 1/(2z)$};
\node at (0,0) {$\Sb$};
\node at (0,-.55) {Milsted--Vidal matching};
\node at (0,-1.04) {$E_X\ll 1/(2z),\quad q=1$};
\node at (0,-2.15) {Also includes states with};
\node at (0,-2.57) {$E_X>1/(2z)$};
\end{tikzpicture}

%% file: sections/04-discussion.tex
\section{Discussion of the physical implications}\label{sec:discussion}
\subsection{The tensor network picture}\label{sec:picture}

\begin{figure}[tbp]
\centering
\input{figures/cells}
\caption{The discretization of the flat background (left) and its interpretation in terms of Euclidean MERA for $q=1$ (right). Each rectangle contains one euclideon (circle). Disentanglers (squares) and isometries (triangles) sew together layers of different spatial resolutions.}\label{fig:cells}
\end{figure}
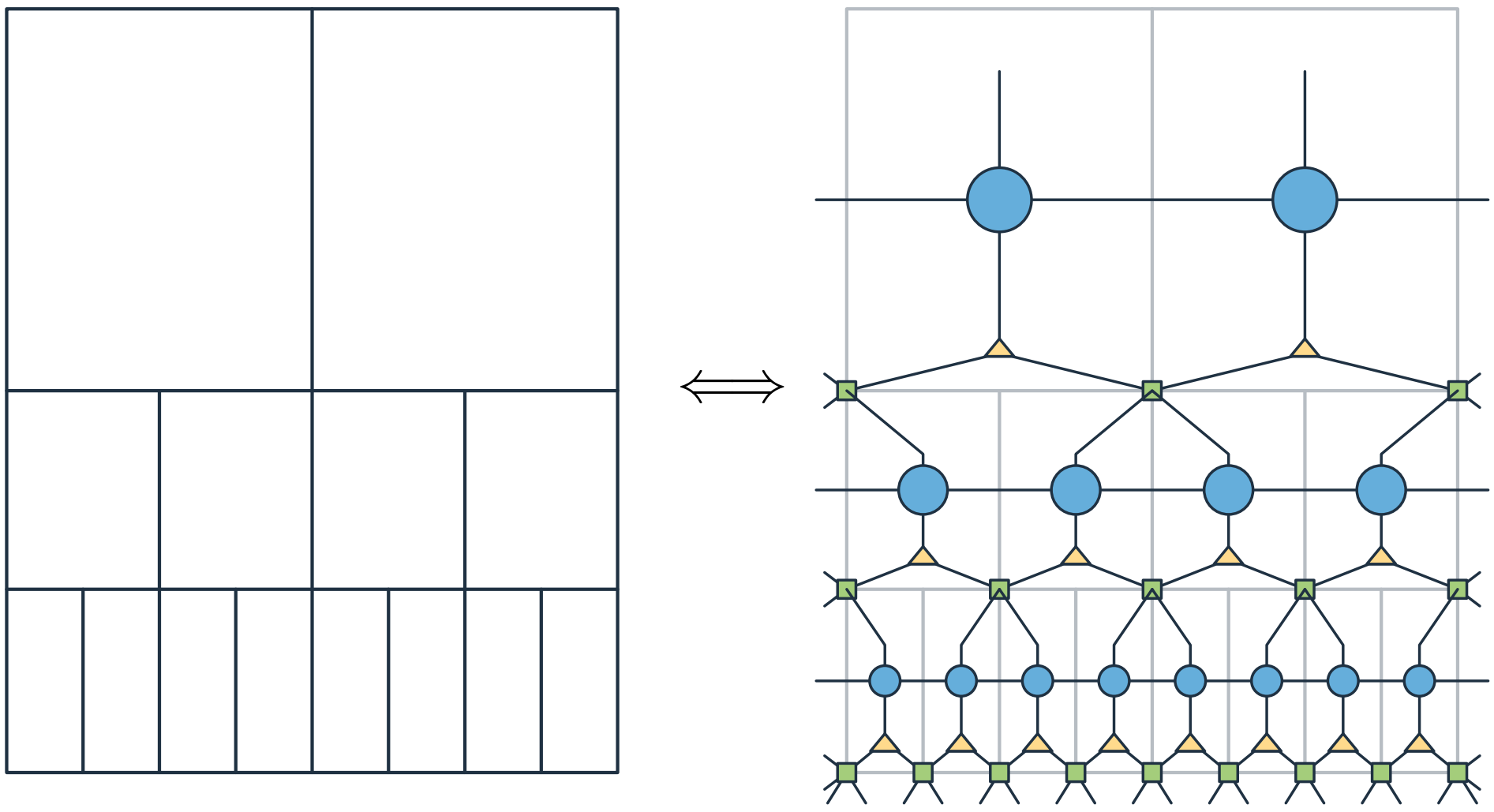

Let us look at \fig{cells}.
On the left is the discretization of the original flat background in ref.~\cite{MTW}.
At different depths on the flat background, the path integral is divided into rectangular cells of different widths. The deeper we go, the greater the coordinate width of a rectangle.
Yet the left panel alone tells us neither which elementary objects of a tensor network these rectangles should correspond to nor how the correspondence should be made.

In the case $q=1$ studied here, each coarse-graining layer made up of quadrilateral disentanglers and triangular isometries is accompanied by just one row of circular euclideons.
The correspondence we have established between the optimized path integral and EMERA now gives us a direct interpretation, drawn from refs.~\cite{MVgeometry,MVMERA}.
A euclideon is understood as a path integral over a patch of flat Euclidean geometry of physical dimensions $\aUV\times\aUV$, and thus admits an interpretation as an elementary cell of the geometry.
Disentanglers and isometries do not themselves correspond to geometric cells. Their task is to sew together, in a nontrivial way, these path integrals at different spatial resolutions.
Accordingly, in the schematic drawing we have placed a euclideon inside each rectangle, and disentanglers and isometries at the seams between adjacent layers of different resolutions.\footnote{There is a noteworthy difference here from the usual AdS/MERA picture. We no longer think of disentanglers and isometries as the elementary cells making up the background geometry. This is precisely the new physical understanding of the left panel that EMERA affords us.}

In fact, the discussion in ref.~\cite{MVMERA} uses a spatial coordinate different from $X$, which we have chosen for convenience in the field-theoretic calculation.
We denote their coordinate by $x$. Its relation to our $X$ can be written as
\begin{equation}\label{eq:smallx}
 x=\frac{R}{\aUV Z}X,
\end{equation}
where $\aUV$ is a constant introduced in ref.~\cite{MVMERA}. We refer the reader to the discussion in \app{identifications}.
The appeal of this coordinate is readily seen by substituting into eq.~\eqref{eq:hyp2}. At any depth, a unit coordinate interval $\Delta x=1$ along a spatial slice gives the very same physical distance $\aUV$.
Thus, if we draw one circle representing a euclideon per unit interval $\Delta x=1$ in the tensor network, the network gives a very graphic picture of a background geometry in which the elementary motifs represent elementary regions of equal physical size.
One might think here of Escher's famous tessellations of the hyperbolic plane.
On the other hand, in the original work~\cite{MTW}, since the momentum cutoff scale is $1/Z$, the authors chose a characteristic coordinate size for each rectangular cell that grows with depth $Z$ as
\begin{equation}\label{eq:char}
 \Delta X\sim Z.
\end{equation}
According to eq.~\eqref{eq:hyp2}, this means that each rectangular cell has physical size $R$.
Thus, with the interpretation provided by our matching, we obtain
\begin{equation}\label{eq:scale}
 \aUV=R.
\end{equation}

We find eq.~\eqref{eq:scale} quite reasonable.
In early work on the AdS/MERA correspondence~\cite{Swingle,EvenblyVidalGeometry2011,MatsuedaBlackHole2013,MolinaGappedGeometry2013,MolinaPriorBlackHole2014,EvenblyVidalMinimalUpdates2015,Bao,SwingleBulkLocality2012,HartmanMaldacena2013}, it was pointed out that when an ordinary MERA network is assigned an AdS geometric interpretation, the proper distance between its lattice sites is of the order of the AdS radius~\cite{Bao,SwingleBulkLocality2012,HartmanMaldacena2013}.
Local physics on finer, sub-AdS scales is therefore not directly reflected in the graph of the tensor network and must be carried by additional structure.
Of course, the EMERA construction of ref.~\cite{MVMERA} allows us to choose larger $q$ and thereby refine the geometric resolution further,
\begin{equation}\label{eq:finer}
 \aUV=\frac{R}{q}.
\end{equation}
Interestingly, in section~6 of ref.~\cite{MTW} the authors also explored the possibility of refining the geometric resolution to a scale of order $R/c$, using the special structure of CFTs with large central charge.
Whether these two approaches to refining the geometry are related in some way is a question worth pursuing.

\subsection{An apparent paradox}\label{sec:paradox}

If the optimized path integral corresponds to EMERA rather than ordinary MERA, why did ~\cite{MTW} also succeed in studying it with cMERA?

To answer this question, we must look more closely at how the correspondence between the optimized path integral and cMERA was originally established in ref.~\cite{MTW}.
The two objects actually compared were the scale-dependent wave functional prepared by the optimized Euclidean path integral and the scale-dependent quantum state constructed by cMERA.
The nontrivial finding was that the two essentially coincide in the sense that they have the following structure,
\begin{equation}\label{eq:scale-state}
 \ket{\Psi(u)}=
 \left[\prod_{|k|<\Lambda}\ket{0_k}\right]\otimes
 \left[\prod_{|k|>\Lambda}\ket{\Omega_\Lambda^k}\right].
\end{equation}
The modes below the cutoff are in the CFT vacuum, while those above it retain the structure of the reference state.\footnote{This follows from the principle used to construct cMERA in ref.~\cite{MTW}. Below the momentum cutoff the entangler $K$ is chosen so that $K+L$ coincides with the dilatation generator of the CFT. Thus at every scale the modes below the cutoff are in the CFT vacuum.}
This observation was in turn taken as support for a correspondence between a hyperbolic constant-time slice and cMERA.

It is therefore too imprecise simply to ask why the optimized path integral can correspond both to cMERA and to EMERA.
The two uses of the word \emph{correspondence} refer to different physical questions.
The question we should really ask is the following.
If, at the level of linear maps, the optimized path integral includes the Euclidean evolution implemented by the euclideons, how could ref.~\cite{MTW} use cMERA to describe correctly the low-energy structure of the state prepared by this path integral without introducing any such evolution at all?

The answer is actually quite straightforward.
Recall eq.~\eqref{eq:wplus} of \sect{motivation}. The physical operation that EMERA adds to MERA is Euclidean propagation.
For the CFT vacuum, however,
\begin{equation}\label{eq:euclidean-vacuum}
 \TrM^q\ket{0}\simeq e^{-qH}\ket{0}\propto\ket{0}.
\end{equation}
Consequently,
\begin{equation}\label{eq:same-vacuum}
 \W_+\ket{0}\propto \W\ket{0}.
\end{equation}
And in the comparison made in ref.~\cite{MTW}, the state below the cutoff was precisely the CFT vacuum.
In other words, the low-energy part of the state examined in ref.~\cite{MTW} happened to be insensitive to the most important physical difference between MERA and EMERA.
It is therefore hardly surprising that the original comparison could succeed.

\subsection{Euclidean MERA rather than MERA}\label{sec:why-emera}

Although the apparent paradox of the preceding subsection has a natural explanation, we still find it more appropriate on physical grounds to associate the optimized path integral of ref.~\cite{MTW} with EMERA rather than ordinary MERA.
To see how special the successful matching to the cMERA state is, let us perturb the CFT vacuum slightly,
\begin{equation}\label{eq:perturbation}
 \ket{\psi}=\frac{\ket{0}+\eta\ket{\alpha}}{\sqrt{1+|\eta|^2}},
 \qquad |\eta|\ll 1,
\end{equation}
where $\ket{\alpha}$ is a normalized CFT energy eigenstate with nonzero excitation energy $E_{\alpha,X}$ in the low-energy range discussed in \sect{matching}.
With the fixed-$X$ identification of Hilbert spaces used in \sect{matching}, the effective continuum description of ordinary MERA gives, after one elementary layer, the same normalized state,
\begin{equation}\label{eq:psiM}
 \ket{\psi_M}=\frac{\ket{0}+\eta\ket{\alpha}}{\sqrt{1+|\eta|^2}}.
\end{equation}
In the effective continuum description of EMERA, however, one can show that the resulting normalized state is
\begin{equation}\label{eq:psiE}
 \ket{\psi_E}=\frac{\ket{0}+\eta e^{-zE_{\alpha,X}}\ket{\alpha}}
 {\sqrt{1+|\eta|^2 e^{-2zE_{\alpha,X}}}}.
\end{equation}
According to the low-energy matching of \sect{matching}, the latter is the effective low-energy action of the optimized path integral.
We see that the physical role of the euclideons, which went unnoticed in matching the vacuum, becomes apparent even for a small excitation about the vacuum.

We think this subtlety deserves particular attention in the context of the surface/state correspondence~\cite{Surface,SurfaceCMERA}.
Recall that in the original proposal~\cite{Surface}, for two topologically trivial closed surfaces $\Sigma_1$ and $\Sigma_2$ related by a smooth deformation preserving convexity, the corresponding pure states were described by
\begin{equation}\label{eq:surface-states}
 \ket{\Phi(\Sigma_1)}=U(s_1,s_2)\ket{\Phi(\Sigma_2)},
\end{equation}
where
\begin{equation}\label{eq:surface-unitary}
 U(s_1,s_2)=\mathcal{P}\exp\left[-i\int_{s_2}^{s_1}\widehat M(s)\,\ud s\right],
\end{equation}
and $\widehat M(s)$ was taken to be Hermitian.
This also made it very natural to realize the surface/state correspondence using cMERA~\cite{SurfaceCMERA}.
Here, however, lies a subtle point.
If all we wish to describe is how the corresponding state changes as the surface is deformed, there is no difficulty in relating these pure states by unitary operations.
But if we further wish to identify the geometric region between two surfaces with a specific quantum map, whether the above unitary map suffices to capture the physical properties of that region becomes a different question.
Our study provides a very concrete example in which a correspondence at the level of
\begin{equation}\label{eq:surface-state}
 \Sigma\longleftrightarrow\ket{\Phi(\Sigma)}
\end{equation}
does not suffice to guarantee a correspondence at the level of
\begin{equation}\label{eq:region-map}
 \mathcal{M}_{\Sigma_1,\Sigma_2}\longleftrightarrow
 V_{\mathcal{M}}\colon\HH_{\Sigma_2}\to\HH_{\Sigma_1}.
\end{equation}
Of course, subsequent developments of the surface/state correspondence, for example ref.~\cite{Circuits}, have already addressed the correspondence between geometric regions and quantum circuits defined by path integrals, explicitly recognizing the physical role of nonunitary circuits (see in particular section~4 and appendix~B of that work).
In any event, our identification of the optimized path integral of ref.~\cite{MTW} gives us a more direct reason to reexamine certain physical arguments based on the cMERA picture in studies of the surface/state correspondence.
Do these arguments rely solely on properties of the states constructed by cMERA, or do they also rely on properties of the maps between scales implicit in cMERA?
In the latter case, the distinction between MERA and EMERA may be of considerable physical importance.

Similar considerations may apply to path-integral optimization and the studies of complexity that grew out of ref.~\cite{MTW} (see refs.~\cite{CaputaPRL,CaputaJHEP,Camargo,Boruch,Cost,Islands,Torus}).
These studies typically seek to reduce the computational cost by varying the background metric of the path integral while leaving the normalized state it prepares unchanged (see, however, refs.~\cite{Camargo,Cost} for related discussions at the operator level).
Our results suggest, however, that one should take care not to confuse optimizing state preparation with optimizing the implementation of a map. The latter means optimizing the cost of implementing a map while keeping its effective low-energy action fixed.
The two problems allow different spaces of variations, and the notions of complexity they involve may also differ.
Of course, this is still an open direction of research suggested by our results.

%% file: figures/cells.tex
\begin{tikzpicture}[x=.64cm,y=.64cm,line join=round,line cap=round]
\definecolor{cellink}{RGB}{31,49,66}
\definecolor{euclideon}{RGB}{101,174,219}
\definecolor{disentangler}{RGB}{164,205,123}
\definecolor{isometry}{RGB}{255,218,140}
\foreach \shift/\ink in {0/cellink,11/cellink!32}{
\begin{scope}[xshift=\shift*.64cm]
 \draw[\ink,thick] (0,0) rectangle (8,10);
 \draw[\ink,thick] (0,2.4)--(8,2.4) (0,5)--(8,5);
 \foreach \i in {1,...,7} \draw[\ink,thick] (\i,0)--(\i,2.4);
 \foreach \i in {2,4,6} \draw[\ink,thick] (\i,2.4)--(\i,5);
 \draw[\ink,thick] (4,5)--(4,10);
\end{scope}}
\node at (9.5,5) {\Large$\Longleftrightarrow$};
\begin{scope}[xshift=7.04cm,draw=cellink,line width=.65pt]
\foreach \n/\w/\h/\y/\t/\r/\u in {2/4/7.5/5/5.55/.42/10,4/2/3.7/2.4/2.83/.32/5,8/1/1.2/0/.38/.20/2.4}{
 \draw (-.4,\h)--(8.4,\h);
 \foreach \i in {1,...,\n}{
  \pgfmathsetmacro{\mx}{(\i-.5)*\w}
  \pgfmathsetmacro{\lx}{(\i-1)*\w}
  \pgfmathsetmacro{\rx}{\i*\w}
  \draw (\mx,\h)--(\mx,\t);
  \draw (\lx,\y)--(\mx-.16,\t-.10)--(\mx+.16,\t-.10)--(\rx,\y);
  \draw[fill=isometry] (\mx,\t+.13)--(\mx-.19,\t-.10)--(\mx+.19,\t-.10)--cycle;
  \ifnum\n=2
    \draw (\mx,\h)--(\mx,\u-.82);
  \else
    \pgfmathsetmacro{\sx}{floor(\i/2)*2*\w}
    \draw (\mx,\h)--(\mx,\h+.47)--(\sx,\u);
  \fi
  \draw[fill=euclideon] (\mx,\h) circle (\r);
 }
 \draw (-.29,\y+.22)--(0,\y)--(-.29,\y-.22);
 \draw (8.29,\y+.22)--(8,\y)--(8.29,\y-.22);
 \foreach \i in {0,...,\n}{
  \pgfmathsetmacro{\xx}{\i*\w}
  \ifnum\n=8
    \draw (\xx-.25,-.4)--(\xx,0)--(\xx+.25,-.4);
  \fi
  \draw[fill=disentangler] (\xx-.12,\y-.12) rectangle (\xx+.12,\y+.12);
 }
}
\end{scope}
\end{tikzpicture}

%% file: sections/05-outlook.tex
\section{Conclusion and outlook}\label{sec:outlook}

We have revisited the optimized path integral with a cutoff proposed in ref.~\cite{MTW} and its holographic geometric interpretation.
Inspired by the work of Milsted and Vidal~\cite{MVgeometry,MVMERA}, we extended the one-boundary path integral originally used to prepare a state to a two-boundary path integral describing a quantum map.
Using the CFT path integral on a genuinely hyperbolic background as an intermediary, we studied the low-energy correspondence between the optimized path integral and Euclidean MERA.
For a free massless scalar field on the infinite line, we argued that, if we take seriously the criterion for identifying geometries adopted in ref.~\cite{MVMERA}, the low-energy counterpart of the optimized path integral should be Euclidean MERA rather than ordinary MERA.
It is worth noting that this conclusion is independent of the precise form of the various cutoff functions studied here at high momenta.
This identification is quite compatible with the nontrivial observation in ref.~\cite{MTW} that the scale-dependent wave functional prepared by the optimized path integral matches the scale-dependent state constructed by cMERA.
Indeed, it gives us a richer and more precise physical understanding of the tensor network picture of that path integral. It may also offer new insights into the surface/state correspondence~\cite{Surface,SurfaceCMERA} and into the study of holographic complexity based on path-integral optimization~\cite{CaputaPRL,CaputaJHEP,Camargo,Boruch,Cost,Islands,Torus}.

There are several natural extensions of this work.
The first is to test the matching between the optimized path integral and EMERA for a system on a circle.
Our preliminary observations suggest that on the infinite line the decay of the individual momentum modes in the CFT vacuum wave functional and the local spatial resolution required by hyperbolic geometry naturally point to the same depth-dependent momentum cutoff scale.
On a circle, the two considerations no longer agree as a matter of course.
Moreover, the compactness of the circle affects technical details such as the identification of Hilbert spaces in ways that differ from the case of the infinite line.
For the time being, we therefore leave this as a separate problem.

Another question of particular interest to us is the construction of Euclidean MERA in continuum field theory, that is, a continuous Euclidean MERA (cEMERA).
As illustrated in \sect{picture}, the EMERA picture allows us to distinguish more finely the physical roles of the different elementary tensors making up a holographic tensor network.
We would like to understand how to construct, starting from continuum quantum field theory, continuous generators for these different roles, so that the resulting cEMERA both prepares the correct states at each scale and faithfully describes the linear maps between scales.

Finally, we are particularly keen to extend this work to interacting CFTs, especially holographic CFTs.
Looking back at ref.~\cite{MTW} and the subsequent work on path-integral optimization~\cite{CaputaPRL,CaputaJHEP}, we should keep in mind an important motivation for this line of research.
Although cMERA offers an appealing way to understand holographic tensor networks starting from continuum field theory, its early explicit constructions were largely confined to free fields (see, however, refs.~\cite{CotlerGaussian2016,CotlerWeak2019,CotlerRGCircuits2019,FernandezInteracting2019,FernandezNonGaussian2020,FernandezStrong2021,FernandezLargeN2022}), whereas the CFTs of real interest in holography are strongly interacting.
From this perspective, the idea in refs.~\cite{CaputaPRL,CaputaJHEP} of using universal properties of CFTs to obtain a holographic geometry by varying the background metric of the path integral was an ingenious development.
Yet we think that the idea of optimizing the path integral starting from the actual field-theoretic degrees of freedom, as in ref.~\cite{MTW}, retains a distinctive appeal.
It offers the prospect of obtaining the optimized geometry and, beyond that, of understanding more concretely how the path integral of the original field theory can be organized into a computation with this geometric interpretation.
It is worth emphasizing that the strategy for identifying geometries proposed in \sect{strategy} does not itself rely on free field theory, although so far we have implemented it only in a free field model.
If a suitable optimization prescription can be found in a genuine holographic CFT, and if a correspondence with the CFT path integral on the associated holographic geometry can be established at the level of low-energy linear maps, this may give us a more direct physical basis for understanding holographic geometry and its tensor network structure from within quantum field theory.

%% file: appendices/A-identifications.tex
\section{Two identifications of Hilbert spaces}\label{app:identifications}
\subsection{Identifying the Hilbert spaces}\label{sec:identifying}

\begin{figure}[htbp]
\centering
\input{figures/slices}
\caption{The dashed lines indicate how field degrees of freedom at the two ends are put in correspondence. They do not represent actual trajectories of the field. Both panels are drawn in the $(X,Z)$ coordinates.}\label{fig:slices}
\end{figure}
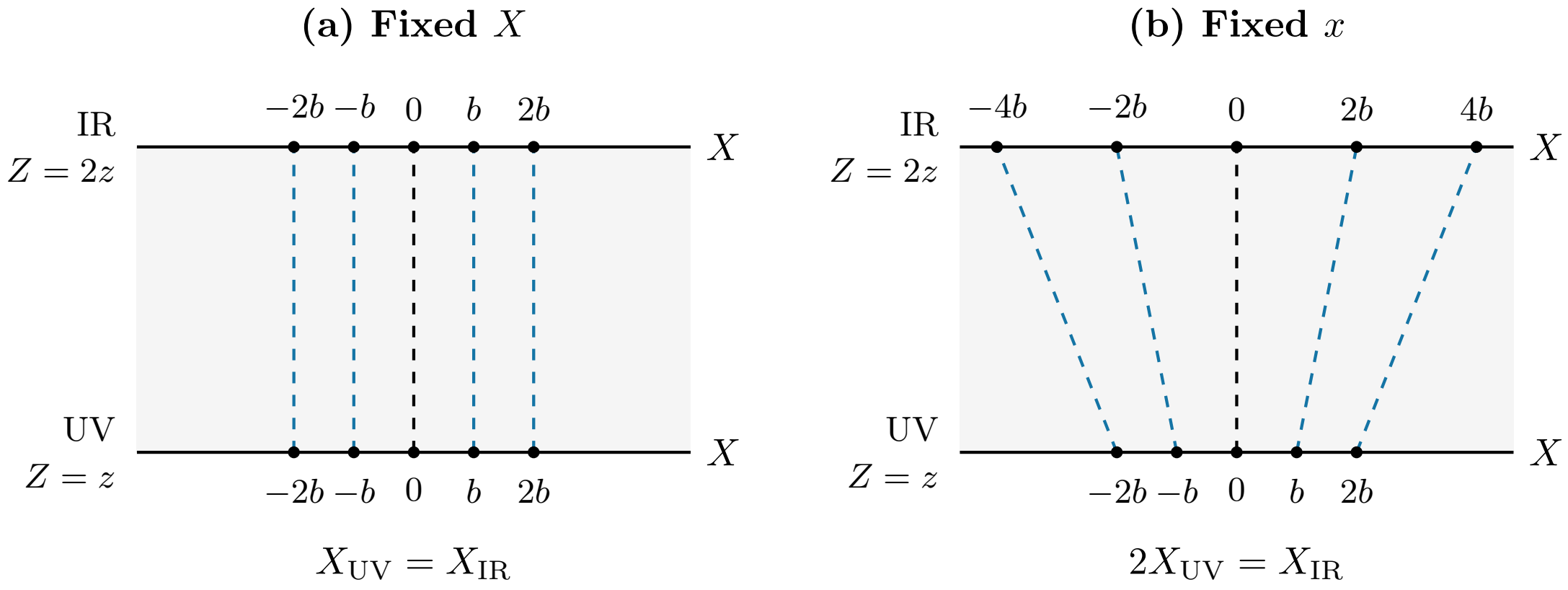

In fact, for the Hamiltonian studied here,
\begin{equation}\label{eq:hami}
 H_X=\frac12\int_{\R}\ud X\left[\hp_X(X)^2+
 \bigl(\partial_X\hf_X(X)\bigr)^2\right],
\end{equation}
the key expression~\eqref{eq:khyp} in the main text means precisely that
\begin{equation}\label{eq:impl}
 \mel{\pU}{\Vh}{\pI}=\KK_{\hyp}[\pU,\pI]
 \propto\mel{\pU}{e^{-zH_X}}{\pI}.
\end{equation}
This is hardly surprising, since a standard Euclidean path integral gives the matrix element of the corresponding Euclidean time evolution operator in the field-configuration representation.
From eq.~\eqref{eq:impl} we identify
\begin{equation}\label{eq:vhat}
 \Vh\propto e^{-zH_X}.
\end{equation}
Indeed, with this identification of Hilbert spaces, the effective CFT maps corresponding to an elementary layer of ordinary MERA and of Euclidean MERA studied in ref.~\cite{MVMERA} and reviewed in \sect{motivation} are, respectively,
\begin{equation}\label{eq:fixed-X-maps}
 \begin{aligned}
 \VM&\propto 1,\\
 \VE&\propto e^{-zH_X}.
 \end{aligned}
\end{equation}

The purpose of this appendix is to show that $\Vh$ in eq.~\eqref{eq:vhat} and $\Vhyper$ in eq.~\eqref{eq:vhy}, reviewed in \sect{motivation}, are essentially the linear maps implemented by the CFT path integral over the very same strip under two different identifications of Hilbert spaces.\footnote{In addition, eq.~\eqref{eq:khyv} implicitly specifies the direction of the map,
$\Vh\colon\HH_{\IR}\longrightarrow\HH_{\UV}.$
The same applies to $\Vf$.
Thus $\Vh$ in eq.~\eqref{eq:vhat} and $\Vhyper$ in eq.~\eqref{eq:vhy} go in opposite directions.
The choice of direction is of course a convention.
We retain this arrangement because \sect{motivation} follows the coarse-graining direction of ref.~\cite{MVMERA} faithfully, whereas \sect{formulation} follows the direction in which the path integral prepares a state in ref.~\cite{MTW}.}
To understand precisely what we mean by an identification of Hilbert spaces, note that the path integral itself connects two spatial slices.
On each slice we can define a field and its corresponding Hilbert space, so that
\begin{equation}\label{eq:abstract-map}
 V\colon\HH_{\IR}\longrightarrow\HH_{\UV}.
\end{equation}
When we try to represent this map as an operator acting on a single Hilbert space, however, we must answer a question.
By what rule should we put the field degrees of freedom on the two slices in one-to-one correspondence?
Different identifications of Hilbert spaces are precisely different answers to this question.

We illustrate two such correspondences in \fig{slices}.
In \fig{slices}(a), the field degrees of freedom at points with the same spatial coordinate $X$ on the two boundaries are identified.
This choice is more convenient for the comparison of path integrals we wish to make.
Indeed, in the original coordinates $(X,Z)$, Weyl invariance gives the action on the hyperbolic background exactly the same form as the action on the flat background.
Thus the difference between the two propagation kernels, insofar as it depends on the boundary field configurations, comes entirely from the introduction of $f(|k|Z)$.

Figure~\ref{fig:slices}(b), on the other hand, illustrates the identification of Hilbert spaces adopted in ref.~\cite{MVMERA}.
It has a rather natural motivation that can be traced to a very simple visual observation.
In the diagram of Euclidean MERA in \fig{networks}, the euclideons that recur in different layers are all drawn as elementary units of the same size.
If we wish to take the geometric interpretation of this tensor network seriously, it is natural to ask further that these units, drawn to the same size in the network, also have the same physical size in the corresponding background geometry (see also ref.~\cite{MVgeometry}).
Accordingly, at every depth the physical distance between adjacent local degrees of freedom is prescribed to be the same constant $\aUV$ (see Rule~2 of ref.~\cite{MVMERA}).
In the original coordinates $(X,Z)$ of the hyperbolic background, however, the spatial proper length element at fixed depth $Z$ is
\begin{equation}\label{eq:dl-X}
 \ud l=\frac{R}{Z}|\ud X|.
\end{equation}
Thus adjacent degrees of freedom at the same physical separation have different coordinate separations at different depths.
To label these degrees of freedom by the same set of spatial coordinates at different depths, it is natural to introduce a new spatial coordinate
\begin{equation}\label{eq:new-x}
 x=\frac{R}{\aUV Z}X,
\end{equation}
so that
\begin{equation}\label{eq:dl-x}
 \ud l=\aUV|\ud x|.
\end{equation}
Matching the field degrees of freedom at points with the same coordinate $x$ on the two boundaries therefore amounts to matching them successively in steps of the same physical distance $\aUV$.
This coordinate description also reflects more naturally the recurrence of elementary units of the same physical size in the tensor network.
Interestingly, although identifying the degrees of freedom at the two ends becomes graphically simpler in the $x$ coordinate, the operator expression for the linear map implemented by the path integral becomes more complicated, as a comparison of eqs.~\eqref{eq:vhy} and~\eqref{eq:vhat} shows.
The reason is simple. The rescaling, originally reflected in the change in coordinate spacing between discrete points at the two ends, is now incorporated explicitly into the operator expression for the linear map.

\input{appendices/A2-change-of-coordinates}

\input{appendices/A3-low-energy}

%% file: figures/slices.tex
\begin{tikzpicture}[font=\small,x=1cm,y=1cm]
\definecolor{rulerblue}{RGB}{20,116,165}
\foreach \s/\ratio/\titletext/\mapping in {0/1/{(a) Fixed $X$}/{$X_{\UV}=X_{\IR}$},7.55/2/{(b) Fixed $x$}/{$2X_{\UV}=X_{\IR}$}}{
 \begin{scope}[xshift=\s cm]
 \fill[black!4] (-2.54,0) rectangle (2.54,2.8);
 \node[font=\bfseries\small] at (0,3.9) {\titletext};
 \node at (0,-1.02) {\mapping};
 \foreach \y/\lab/\zlab in {2.8/IR/{2z},0/UV/z}{
   \draw[thick] (-2.54,\y)--(2.54,\y) node[right] {$X$};
   \node[anchor=east,align=right,font=\footnotesize] at (-2.60,\y) {\lab\\$Z=\zlab$};
 }
 \foreach \i/\lab/\dbl in {-2/{-2b}/{-4b},-1/{-b}/{-2b},0/0/0,1/b/{2b},2/{2b}/{4b}}{
  \ifnum\i=0 \def\pcol{black}\else \def\pcol{rulerblue}\fi
  \draw[thick,dashed,\pcol] (.55*\i,0)--(.55*\i*\ratio,2.8);
  \fill (.55*\i,0) circle (1.55pt) node[below=3pt,font=\footnotesize] {$\lab$};
  \fill (.55*\i*\ratio,2.8) circle (1.55pt) node[above=3pt,font=\footnotesize] {$\ifnum\ratio=1 \lab\else\dbl\fi$};
 }
 \end{scope}
}
\end{tikzpicture}

%% file: appendices/A2-change-of-coordinates.tex
\subsection{Relation between the two identifications}\label{sec:change}

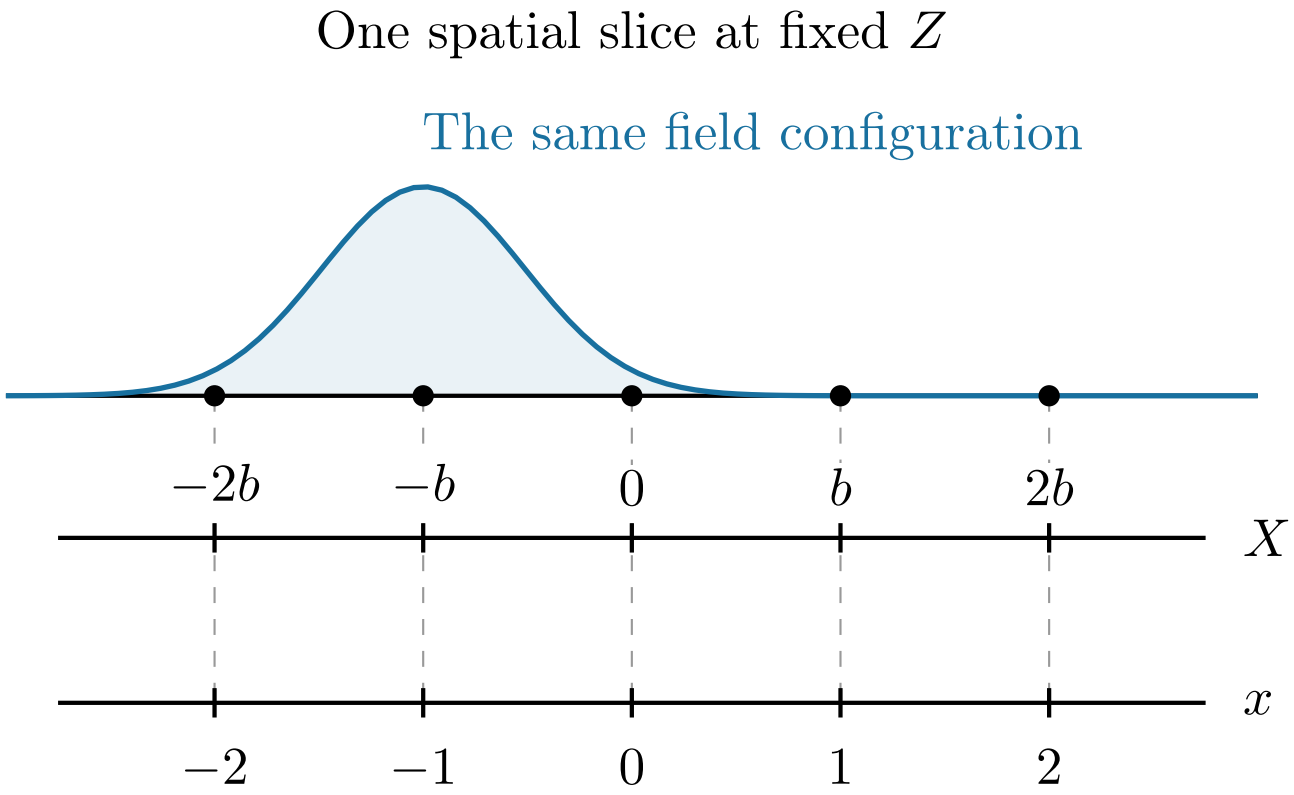
\begin{figure}[tbp]
\centering
\input{figures/rulers}
\caption{Here $b=\aUV Z/R$. The two rulers label the same set of physical points.}\label{fig:rulers}
\end{figure}

We now establish explicitly the relation between $\Vh$ in eq.~\eqref{eq:vhat} and $\Vhyper$ in eq.~\eqref{eq:vhy}.
For this purpose let us first focus on a spatial slice at fixed depth $Z$, with a scalar field on it, as in \fig{rulers}.
We can label the points of the space on which the field lives using two rulers with different graduations.
The first uses the original spatial coordinate $X$, the second the coordinate $x=\frac{R}{\aUV Z}X$.
Suppose that with the first ruler we describe a field configuration as $\varphi(X)$.
With the second ruler the same field configuration should then be described as
\begin{equation}\label{eq:xx}
 \tv(x)=\varphi\left(\frac{\aUV Z}{R}x\right).
\end{equation}
We can therefore introduce a linear map $J_Z$ that puts each field-configuration basis vector $\ket{\varphi(X)}_X$ in the first description in correspondence with the respective basis vector $\ket{\tv(x)}_x$ in the second,
\begin{equation}\label{eq:jz}
 J_Z\ket{\varphi(X)}_X=
 \fieldket{\varphi\left(\frac{\aUV Z}{R}x\right)}_x.
\end{equation}
We have temporarily suppressed the measure normalization factors for these generalized basis vectors.
Since the field-configuration eigenstates form a complete basis, this correspondence also determines how to pass between the two descriptions of an arbitrary state.
With compatible regularization and normalization conventions, it is an inner-product-preserving identification of Hilbert spaces.

With the aid of $J_Z$, we shall first establish the following relation between $\Vh$ in eq.~\eqref{eq:vhat} and $\Vhyper$ in eq.~\eqref{eq:vhy},
\begin{equation}\label{eq:relation}
 \Vhyper^\dagger\propto J_z\Vh J_{2z}^\dagger.
\end{equation}
We shall then show by explicit calculation that this relation does indeed allow us to start from the operator expression obtained with the fixed-$X$ identification,
\begin{equation}\label{eq:zhx}
 \Vh\propto e^{-zH_X},
\end{equation}
and recover the operator expression for the fixed-$x$ identification,
\begin{equation}\label{eq:minus-id}
 \Vhyper\propto e^{-(\log 2)(qH-iD)},
\end{equation}
which is the result of ref.~\cite{MVMERA} reviewed in \sect{motivation}.

\begin{figure}[tbp]
\centering
\input{figures/routes}
\caption{Two representations of the CFT path integral on the same hyperbolic strip, corresponding to the two identifications of Hilbert spaces. Each horizontal arrow changes only the description of a state on a single slice. Each vertical arrow represents the map implemented by the path integral over the entire strip. We follow the conventions of the main text. Since $\Vhyper$ in \sect{motivation} goes from the UV to the IR and $\Vh$ in \sect{matching} goes from the IR to the UV, the map on the right is $\Vhyper^\dagger$.}\label{fig:routes}
\end{figure}
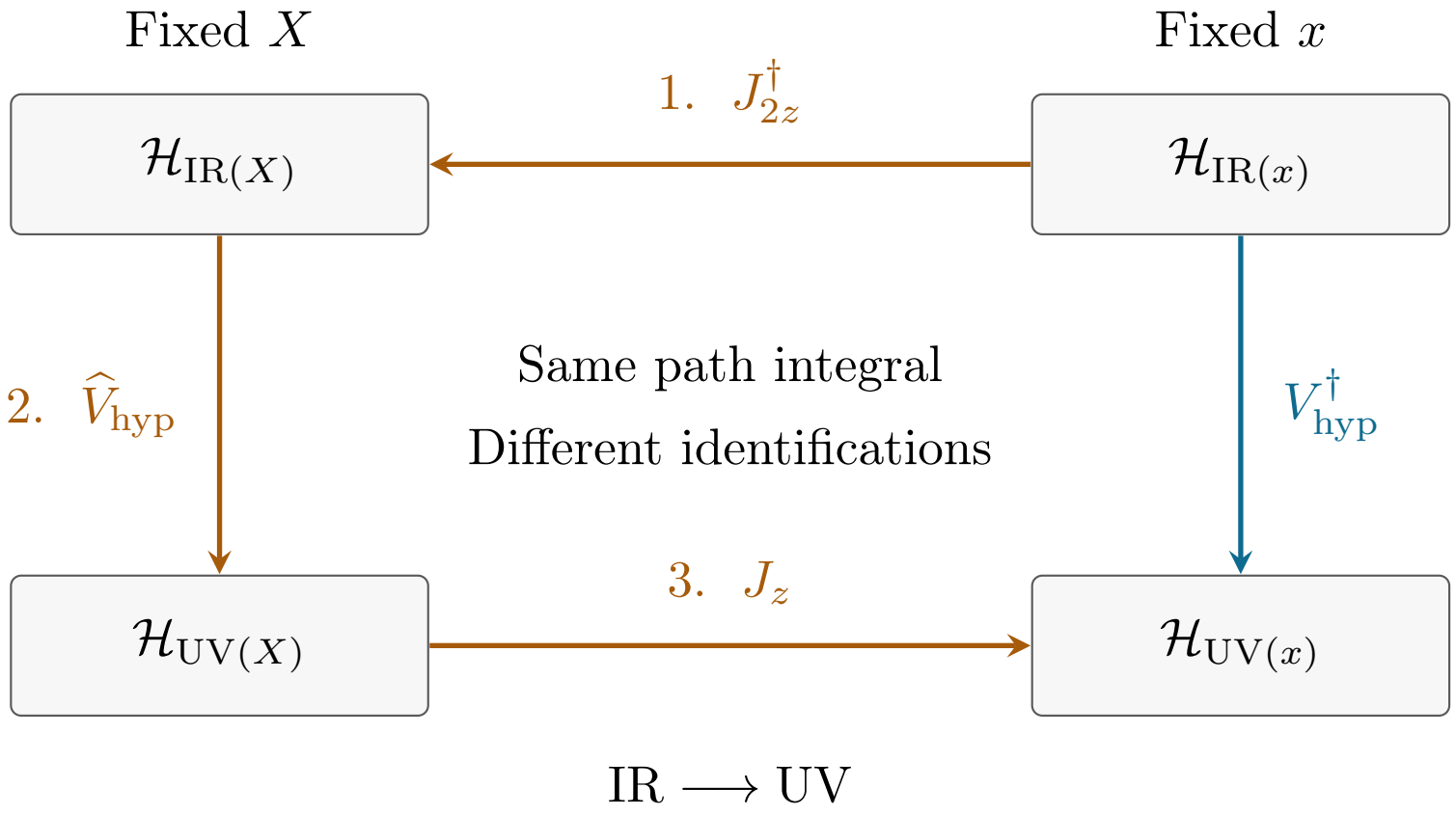

Let us start in the upper right corner of \fig{routes}.
Suppose we specify a state on the IR boundary, describing it in the $x$ coordinate as $\ket{\psi_{\IR}}_x$.
We wish to find the state on the UV boundary after the path integral over the entire strip, again in the $x$ coordinate.
By definition the result is
\begin{equation}\label{eq:desired-output}
 \Vhyper^\dagger\ket{\psi_{\IR}}_x,
\end{equation}
up to an overall normalization factor that we set aside for the moment.
Suppose, however, that the path integral operator we have at hand is eq.~\eqref{eq:zhx}, expressed in the $X$ coordinate.
We can accomplish the same task by the following route.

First, we use $J_{2z}^\dagger$\footnote{Notice that eq.~\eqref{eq:jz} only converts the $X$ description of a state to its $x$ description on the very same spatial slice. Since this identification of Hilbert spaces preserves inner products, the reverse conversion is implemented by $J_Z^\dagger$.}
to convert the IR boundary state to the $X$ description,
\begin{equation}\label{eq:route-one}
 \ket{\psi_{\IR}}_X=J_{2z}^\dagger\ket{\psi_{\IR}}_x.
\end{equation}
Second, we perform the actual path integral over the strip,
\begin{equation}\label{eq:route-two}
 \begin{aligned}
 \ket{\psi_{\UV}}_X&=\Vh\ket{\psi_{\IR}}_X\\
 &=\Vh J_{2z}^\dagger\ket{\psi_{\IR}}_x.
 \end{aligned}
\end{equation}
Third, we use $J_z$ to convert the resulting UV boundary state back to the $x$ description,
\begin{equation}\label{eq:route-three}
 \begin{aligned}
 \ket{\psi_{\UV}}_x&=J_z\ket{\psi_{\UV}}_X\\
 &=J_z\Vh J_{2z}^\dagger\ket{\psi_{\IR}}_x.
 \end{aligned}
\end{equation}
By passing between the two coordinate descriptions, we have now accomplished precisely what we wanted $\Vhyper^\dagger$ to do.
Thus
\begin{equation}\label{eq:two-routes}
 \Vhyper^\dagger\ket{\psi_{\IR}}_x\propto J_z\Vh J_{2z}^\dagger\ket{\psi_{\IR}}_x.
\end{equation}
Moreover, we made no special choice whatsoever of the input state $\ket{\psi_{\IR}}_x$.
The overall proportionality factor comes solely from the convention for normalizing the path integral operator and is independent of the input state.
This gives precisely the operator relation~\eqref{eq:relation}.

Having proved eq.~\eqref{eq:relation}, we can immediately substitute eq.~\eqref{eq:zhx} into it to obtain
\begin{equation}\label{eq:sub}
 \Vhyper^\dagger\propto J_z e^{-zH_X}J_{2z}^\dagger.
\end{equation}
We shall now concentrate on the entire operator on the right-hand side of eq.~\eqref{eq:sub} and see whether we can bring it to the form~\eqref{eq:minus-id} given in ref.~\cite{MVMERA}.
To this end, let us rewrite it slightly.
First note that since $J_z$ is an invertible map preserving inner products, we have
\begin{equation}\label{eq:J-unitary}
 J_z^\dagger J_z=1.
\end{equation}
We may therefore insert an identity on the right-hand side of eq.~\eqref{eq:sub} as follows,
\begin{equation}\label{eq:insert-identity}
 \begin{aligned}
 J_z e^{-zH_X}J_{2z}^\dagger
 &=J_z e^{-zH_X}\underbrace{J_z^\dagger J_z}_{1}J_{2z}^\dagger\\
 &=\bigl(J_z e^{-zH_X}J_z^\dagger\bigr)
 \bigl(J_z J_{2z}^\dagger\bigr).
 \end{aligned}
\end{equation}
On the other hand, the usual rules for operator exponentials give
\begin{equation}\label{eq:conjugate-exp}
 \begin{aligned}
 J_z e^{-zH_X}J_z^\dagger
 &=J_z\left(1-zH_X+\frac{z^2}{2!}H_X^2-\cdots\right)J_z^\dagger\\
 &=1-zJ_z H_X J_z^\dagger
 +\frac{z^2}{2!}\bigl(J_z H_X J_z^\dagger\bigr)^2-\cdots\\
 &=e^{-zJ_z H_X J_z^\dagger}.
 \end{aligned}
\end{equation}
We can thus rewrite the full map we wish to compute in eq.~\eqref{eq:sub} as
\begin{equation}\label{eq:sub2}
 \Vhyper^\dagger\propto
 \underbrace{e^{-zJ_z H_X J_z^\dagger}}_{\text{first factor}}\,
 \underbrace{J_z J_{2z}^\dagger}_{\text{second factor}}.
\end{equation}
Our task is now quite clear. Once we have found $J_z H_X J_z^\dagger$ and $J_z J_{2z}^\dagger$ separately, we shall have the entire map $\Vhyper^\dagger$.

For the second factor we can first show that
\begin{equation}\label{eq:jj}
 J_z J_{2z}^\dagger=e^{-i(\log 2)D}.
\end{equation}
Here $D$ generates the spatial dilatations $U(s)=e^{-isD}$, whose action on field-configuration eigenstates of a scalar field of scaling dimension zero is defined by
\begin{equation}\label{eq:dila}
 e^{-isD}\ket{G(x)}_x=\ket{G(e^{-s}x)}_x.
\end{equation}
The parameter $s$ is the logarithmic scale parameter. For example, $s=\log 2$ doubles the spatial width of a field configuration.\footnote{In particular, for the free massless scalar field studied here, in our conventions the generator of spatial dilatations can be written as
\[
 D=-\frac12\int_{\R}\ud x\,x\bigl[\hp_x(x)\partial_x\hf_x(x)
 +\partial_x\hf_x(x)\hp_x(x)\bigr],
\]
with suitable normal ordering and regularization understood.}

Let us now prove eq.~\eqref{eq:jj} in detail, by acting on an arbitrary field-configuration eigenstate.
Suppose a field configuration on the IR boundary is described in the $x$ coordinate by $G(x)$, and denote the corresponding eigenstate by $\ket{G(x)}_x$.
First act on it with $J_{2z}^\dagger$.
By eq.~\eqref{eq:jz} and the relation $x=\frac{R}{2\aUV z}X$ on the IR boundary $Z=2z$, we have
\begin{equation}\label{eq:J2-action}
 J_{2z}^\dagger\ket{G(x)}_x
 =\fieldket{G\left(\frac{R}{2\aUV z}X\right)}_X.
\end{equation}
We thus obtain a field configuration described in the $X$ coordinate.
Next act on this result with $J_z$.
This time $Z=z$, so that $x=\frac{R}{\aUV z}X$.
In applying $J_z$ we must therefore make the corresponding change of variable in the field configuration just obtained. We find
\begin{equation}\label{eq:jzj2z}
 \begin{aligned}
 J_zJ_{2z}^\dagger\ket{G(x)}_x
 &=J_z\fieldket{G\left(\frac{R}{2\aUV z}X\right)}_X\\
 &=\fieldket{G\left(\frac{R}{2\aUV z}\cdot\frac{\aUV z}{R}x\right)}_x\\
 &=\fieldket{G\left(\frac{x}{2}\right)}_x.
 \end{aligned}
\end{equation}
Setting $s=\log 2$ in eq.~\eqref{eq:dila} and comparing with eq.~\eqref{eq:jzj2z} proves eq.~\eqref{eq:jj}, with compatible conventions for the normalization and phases of the basis vectors.

\input{appendices/A2-operators}

%% file: figures/rulers.tex
\begin{tikzpicture}[x=1.38cm,y=1.08cm,font=\small]
\definecolor{waveblue}{RGB}{24,112,159}
\node at (0,3.46) {One spatial slice at fixed $Z$};
\node[waveblue] at (.58,2.84) {The same field configuration};
\fill[waveblue!9] (-3,1.25)--plot[domain=-3:3,samples=90] (\x,{1.25+1.28*exp(-2.1*(\x+1)*(\x+1))})--(3,1.25)--cycle;
\draw[thick] (-3,1.25)--(3,1.25);
\draw[waveblue,line width=1pt] plot[domain=-3:3,samples=90] (\x,{1.25+1.28*exp(-2.1*(\x+1)*(\x+1))});
\foreach \y/\lab in {.38/X,-.63/x}{
 \draw[thick] (-2.75,\y)--(2.75,\y) node[right=3pt] {$\lab$};
}
\foreach \i/\lab in {-2/{-2b},-1/{-b},0/0,1/b,2/{2b}}{
 \draw[black!40,dashed] (\i,1.25)--(\i,-.63);
 \fill (\i,1.25) circle (2pt);
 \draw[thick] (\i,.29)--(\i,.47) node[above=2pt,fill=white,inner sep=1pt] {$\lab$};
 \draw[thick] (\i,-.54)--(\i,-.72) node[below=2pt] {$\i$};
}
\end{tikzpicture}

%% file: figures/routes.tex
\begin{tikzpicture}[x=1cm,y=1cm,>=stealth,font=\small]
\definecolor{routeA}{RGB}{166,91,10}
\definecolor{routeB}{RGB}{14,107,143}
\node at (0,4.23) {Fixed $X$};
\node at (7,4.23) {Fixed $x$};
\foreach \x/\y/\b/\c in {0/3.3/IR/X,7/3.3/IR/x,0/0/UV/X,7/0/UV/x}{
 \draw[rounded corners=2pt,black!65,fill=black!3] (\x-1.43,\y-.48) rectangle (\x+1.43,\y+.48);
 \node at (\x,\y) {$\HH_{\mathrm{\b}(\c)}$};
}
\draw[->,routeA,line width=1pt] (5.56,3.3)--(1.44,3.3) node[midway,above=4pt] {1.\ \ $J_{2z}^{\dagger}$};
\draw[->,routeA,line width=1pt] (0,2.81)--(0,.49) node[midway,left=4pt] {2.\ \ $\Vh$};
\draw[->,routeA,line width=1pt] (1.44,0)--(5.56,0) node[midway,above=4pt] {3.\ \ $J_z$};
\draw[->,routeB,line width=1pt] (7,2.81)--(7,.49) node[midway,right=4pt] {$\Vhyper^\dagger$};
\node[align=center] at (3.5,1.65) {Same path integral\\[3pt]Different identifications};
\node at (3.5,-.95) {$\IR\longrightarrow\UV$};
\end{tikzpicture}

%% file: appendices/A2-operators.tex
We turn next to the other term in eq.~\eqref{eq:sub2}, namely $J_z H_X J_z^\dagger$.
From the expression~\eqref{eq:hami} for the Hamiltonian we see that we must first deal separately with $J_Z\hf_X(X)J_Z^\dagger$ and $J_Z\hp_X(X)J_Z^\dagger$.
The key to what follows is a simple fact. For the same physical quantum state and the same physical field configuration, all we have changed is the coordinate description. The corresponding probability amplitude is therefore unchanged.
More explicitly, for an arbitrary state $\ket{\psi}_X$ let its wave functional in the field-configuration representation in the $X$ coordinate be
\begin{equation}\label{eq:wave-X}
 \Psi_X[\varphi]:={}_X\braket{\varphi(X)}{\psi}_X.
\end{equation}
When we use $J_Z$ to express this state in the $x$ coordinate,
\begin{equation}\label{eq:state-x}
 \ket{\tp}_x=J_Z\ket{\psi}_X,
\end{equation}
we can verify that the wave functional in the new representation satisfies
\begin{equation}\label{eq:wavef}
 \begin{aligned}
 \Psi_x[\tv]&:={}_x\braket{\tv(x)}{\tp}_x\\
 &={}_x\mel{\tv(x)}{J_Z}{\psi}_X\\
 &={}_X\mel{\varphi(X)}{J_Z^\dagger J_Z}{\psi}_X\\
 &={}_X\braket{\varphi(X)}{\psi}_X\\
 &=\Psi_X[\varphi].
 \end{aligned}
\end{equation}
In the third line we used eq.~\eqref{eq:jz}.
Let us first prove that
\begin{equation}\label{eq:proof1}
 J_Z\hf_X(X_0)J_Z^\dagger=\hf_x(X_0/b).
\end{equation}
To this end, we first examine the wave functional obtained by acting with $J_Z\hf_X(X_0)J_Z^\dagger$ on an arbitrary state $\ket{\tp}_x$,
\begin{equation}\label{eq:pr11}
 \begin{aligned}
 {}_x\mel{\tv(x)}{J_Z\hf_X(X_0)J_Z^\dagger}{\tp}_x
 &={}_X\mel{\varphi(X)}{\hf_X(X_0)}{\psi}_X\\
 &=\varphi(X_0)\Psi_X[\varphi]\\
 &=\tv(X_0/b)\Psi_x[\tv].
 \end{aligned}
\end{equation}
In the penultimate step we used
\begin{equation}\label{eq:time1}
 {}_X\mel{\varphi(X)}{\hf_X(X_0)}{\psi}_X=\varphi(X_0)\Psi_X[\varphi],
\end{equation}
and in the last step we used eqs.~\eqref{eq:xx} and~\eqref{eq:wavef}.
On the other hand, from
\begin{equation}\label{eq:time2}
 {}_x\mel{\tv(x)}{\hf_x(x_0)}{\tp}_x=\tv(x_0)\Psi_x[\tv]
\end{equation}
we have
\begin{equation}\label{eq:pr12}
 {}_x\mel{\tv(x)}{\hf_x(X_0/b)}{\tp}_x
 =\tv(X_0/b)\Psi_x[\tv].
\end{equation}
Comparing eqs.~\eqref{eq:pr11} and~\eqref{eq:pr12} immediately gives eq.~\eqref{eq:proof1}.

We now prove that
\begin{equation}\label{eq:proof2}
 J_Z\hp_X(X_0)J_Z^\dagger=\frac1b\hp_x(X_0/b).
\end{equation}
Just as eq.~\eqref{eq:wavef} gave the relation between the two wave functionals, we now need the relation between the two functional derivatives (in the usual Schr\"odinger representation in field configurations)
\begin{equation}\label{eq:pi-X}
 \hp_X(X_0)=-i\frac{\delta}{\delta\varphi(X_0)}
\end{equation}
and
\begin{equation}\label{eq:pi-x}
 \hp_x(x_0)=-i\frac{\delta}{\delta\tv(x_0)}.
\end{equation}
Suppose the field configuration undergoes an arbitrary infinitesimal variation,
\begin{equation}\label{eq:variation-X}
 \varphi(X)\longrightarrow\varphi(X)+\delta\varphi(X).
\end{equation}
The first-order variation of the wave functional is then
\begin{equation}\label{eq:del1}
 \delta\Psi_X=\int_{\R}\ud X\,
 \frac{\delta\Psi_X[\varphi]}{\delta\varphi(X)}\delta\varphi(X).
\end{equation}
Now describe the same variation of the field configuration in the other coordinate,
\begin{equation}\label{eq:variation-x}
 \tv(x)\longrightarrow\tv(x)+\delta\tv(x).
\end{equation}
\begin{equation}\label{eq:def2}
 \delta\Psi_x=\int_{\R}\ud x\,
 \frac{\delta\Psi_x[\tv]}{\delta\tv(x)}\delta\tv(x).
\end{equation}
By eq.~\eqref{eq:wavef}, the right-hand sides of eqs.~\eqref{eq:del1} and~\eqref{eq:def2} must agree,
\begin{equation}\label{eq:variations-equal}
 \int_{\R}\ud X\,\frac{\delta\Psi_X[\varphi]}{\delta\varphi(X)}\delta\varphi(X)
 =\int_{\R}\ud x\,\frac{\delta\Psi_x[\tv]}{\delta\tv(x)}\delta\tv(x).
\end{equation}
Using eq.~\eqref{eq:xx}, a short calculation gives
\begin{equation}\label{eq:wavef2}
 \frac{\delta\Psi_X[\varphi]}{\delta\varphi(X_0)}
 =\frac1b\frac{\delta\Psi_x[\tv]}{\delta\tv(X_0/b)}.
\end{equation}
We can now prove eq.~\eqref{eq:proof2} in complete parallel with the proof of eq.~\eqref{eq:proof1}.
From eq.~\eqref{eq:wavef2} and the analogues of eqs.~\eqref{eq:time1} and~\eqref{eq:time2},
\begin{align}
 {}_X\mel{\varphi(X)}{\hp_X(X_0)}{\psi}_X
 &=-i\frac{\delta\Psi_X[\varphi]}{\delta\varphi(X_0)},\label{eq:momentum-X}\\
 {}_x\mel{\tv(x)}{\hp_x(x_0)}{\tp}_x
 &=-i\frac{\delta\Psi_x[\tv]}{\delta\tv(x_0)},\label{eq:momentum-x}
\end{align}
we obtain
\begin{equation}\label{eq:pi-transform}
 \begin{aligned}
 {}_x\mel{\tv(x)}{J_Z\hp_X(X_0)J_Z^\dagger}{\tp}_x
 &={}_X\mel{\varphi(X)}{\hp_X(X_0)}{\psi}_X\\
 &=-i\frac{\delta\Psi_X[\varphi]}{\delta\varphi(X_0)}\\
 &=-\frac{i}{b}\frac{\delta\Psi_x[\tv]}{\delta\tv(X_0/b)}\\
 &=\frac1b\,{}_x\mel{\tv(x)}{\hp_x(X_0/b)}{\tp}_x.
 \end{aligned}
\end{equation}
This proves eq.~\eqref{eq:proof2}.
With eqs.~\eqref{eq:proof1} and~\eqref{eq:proof2} and the further identity\footnote{The first step holds because throughout this calculation we are on a single spatial slice at fixed depth $Z$. The map $J_Z$ is fixed and does not vary with the spatial coordinate $X$ within the slice.}
\begin{equation}\label{eq:proof3}
 \begin{aligned}
 J_Z\partial_X\hf_X(X)J_Z^\dagger
 &=\partial_X\bigl(J_Z\hf_X(X)J_Z^\dagger\bigr)\\
 &=\partial_X\hf_x(X/b)\\
 &=\frac1b\partial_x\hf_x(x),
 \end{aligned}
\end{equation}
we can carry out the calculation,
\begin{equation}\label{eq:jj2}
 \begin{aligned}
 &J_Z H_X J_Z^\dagger\\
 &\quad=\frac12\int_{\R}\ud X\left[
 J_Z\hp_X(X)^2 J_Z^\dagger+J_Z\bigl(\partial_X\hf_X(X)\bigr)^2 J_Z^\dagger\right]\\
 &\quad=\frac12\int_{\R}\ud X\left[
 \bigl(J_Z\hp_X(X)J_Z^\dagger\bigr)^2
 +\bigl(J_Z\partial_X\hf_X(X)J_Z^\dagger\bigr)^2\right]\\
 &\quad=\frac12\int_{\R} b\,\ud x\left[
 \frac{1}{b^2}\hp_x(x)^2+\frac{1}{b^2}\bigl(\partial_x\hf_x(x)\bigr)^2\right]\\
 &\quad=\frac1b\underbrace{\frac12\int_{\R}\ud x\left[
 \hp_x(x)^2+\bigl(\partial_x\hf_x(x)\bigr)^2\right]}_{H}.
 \end{aligned}
\end{equation}
Finally, substituting eqs.~\eqref{eq:jj} and~\eqref{eq:jj2} into eq.~\eqref{eq:sub2} and using $R=q\aUV$, we obtain
\begin{equation}\label{eq:product-adjoint}
 \Vhyper^\dagger\propto e^{-qH}e^{-i(\log 2)D}.
\end{equation}
Taking the Hermitian conjugate gives
\begin{equation}\label{eq:product-map}
 \Vhyper\propto e^{i(\log 2)D}e^{-qH}.
\end{equation}
We now use the exponential identity that follows from the conformal algebra relation
\begin{equation}\label{eq:commutator}
 [D,H]=iH,
\end{equation}
namely,
\begin{equation}\label{eq:exp-identity}
 e^{isD}e^{-q(e^s-1)H}=e^{-s(qH-iD)}.
\end{equation}
In particular, setting $s=\log 2$, we obtain
\begin{equation}\label{eq:recovered}
 \Vhyper\propto e^{-(\log 2)(qH-iD)}.
\end{equation}
This proves eq.~\eqref{eq:minus-id}.

Incidentally, the argument for eq.~\eqref{eq:relation} is independent of the details of the path integral performed between the two spatial slices.
Although it was the hyperbolic background that suggested the spatial coordinate $x$, the linear map $J_Z$ defined in eq.~\eqref{eq:jz} itself involves only a relabeling of the field degrees of freedom on a single spatial slice.
We may therefore use the same labeling for the optimized path integral on the flat background studied here, and establish a relation entirely analogous to eq.~\eqref{eq:relation},
\begin{equation}\label{eq:f-relation}
 V_f^\dagger\propto J_z\Vf J_{2z}^\dagger.
\end{equation}
Here $V_f$ denotes the linear map from the UV to the IR implemented by this optimized path integral with the fixed-$x$ identification of Hilbert spaces.

%% file: appendices/A3-low-energy.tex
\subsection[Matching low-energy matrix elements under the two identifications]{Matching low-energy matrix elements under the two identifications of Hilbert spaces}\label{sec:change-low}

Using the relations established in the preceding subsection between the linear maps in the two identifications of Hilbert spaces, we can now show explicitly that the matching of low-energy matrix elements established in the fixed-$X$ description continues to hold with the identification adopted in ref.~\cite{MVMERA}.

Take two states $\ket{\alpha}_X$ and $\ket{\beta}_X$ on the UV and IR boundaries, respectively.
Following eq.~\eqref{eq:jz}, denote their corresponding descriptions in the $x$ coordinate by
\begin{equation}\label{eq:state-relation}
 \begin{aligned}
 \ket{\alpha}_x&=J_z\ket{\alpha}_X,\\
 \ket{\beta}_x&=J_{2z}\ket{\beta}_X.
 \end{aligned}
\end{equation}
Using eq.~\eqref{eq:relation}, we have
\begin{equation}\label{eq:hyp-transformed}
 \begin{aligned}
 {}_x\mel{\alpha}{\Vhyper^\dagger}{\beta}_x
 &\propto{}_X\mel{\alpha}{J_z^\dagger
 \bigl(J_z\Vh J_{2z}^\dagger\bigr)J_{2z}}{\beta}_X\\
 &={}_X\mel{\alpha}{\Vh}{\beta}_X.
 \end{aligned}
\end{equation}
In exactly the same way, using eq.~\eqref{eq:f-relation}, we have
\begin{equation}\label{eq:f-transformed}
 \begin{aligned}
 {}_x\mel{\alpha}{V_f^\dagger}{\beta}_x
 &\propto{}_X\mel{\alpha}{J_z^\dagger
 \bigl(J_z\Vf J_{2z}^\dagger\bigr)J_{2z}}{\beta}_X\\
 &={}_X\mel{\alpha}{\Vf}{\beta}_X.
 \end{aligned}
\end{equation}
The overall factors in these proportionality relations are independent of the states chosen for the matrix elements.
Thus if, with the fixed-$X$ identification of Hilbert spaces, we have established the matching of normalized matrix elements
\begin{equation}\label{eq:match-X}
 \frac{{}_X\mel{\alpha}{\Vf}{\beta}_X}{{}_X\mel{0}{\Vf}{0}_X}
 =\frac{{}_X\mel{\alpha}{\Vh}{\beta}_X}{{}_X\mel{0}{\Vh}{0}_X},
\end{equation}
then, once the states entering the matrix elements (including the CFT vacua at the two ends used for normalization) are transformed to the corresponding coordinate description, we necessarily have\footnote{To recover the UV-to-IR direction used in ref.~\cite{MVMERA}, we need only take the complex conjugate of both sides of the equality.}
\begin{equation}\label{eq:match-x}
 \frac{{}_x\mel{\alpha}{V_f^\dagger}{\beta}_x}{{}_x\mel{0}{V_f^\dagger}{0}_x}
 =\frac{{}_x\mel{\alpha}{\Vhyper^\dagger}{\beta}_x}{{}_x\mel{0}{\Vhyper^\dagger}{0}_x}.
\end{equation}
Here we have used the fact that $J_Z$ puts the CFT vacua in the two coordinate descriptions in correspondence.

Let us next see explicitly how the low-energy states involved in this matching of matrix elements correspond in the two coordinate descriptions.
Equation~\eqref{eq:jj2} of the preceding subsection gives us just the information we need.
Suppose that on a spatial slice at depth $Z$ we originally describe an energy eigenstate in the $X$ coordinate,
\begin{equation}\label{eq:energy-X}
 H_X\ket{\psi}_X=E_X\ket{\psi}_X.
\end{equation}
Multiplying both sides on the left by $J_Z$ and using eq.~\eqref{eq:jj2} immediately gives
\begin{equation}\label{eq:energy-x}
 H\ket{\psi}_x=\frac{\aUV Z}{R}E_X\ket{\psi}_x,
\end{equation}
where $\ket{\psi}_x=J_Z\ket{\psi}_X$.
Thus in both descriptions the same physical state is an energy eigenstate of the respective Hamiltonian.
With compatible conventions for subtracting the vacuum energy, its excitation energies are related by
\begin{equation}\label{eq:energy-relation}
 E_x=\frac{\aUV Z}{R}E_X.
\end{equation}
In particular, on a slice of given depth, changing the coordinate description simply multiplies all excitation energies by the same positive factor, leaving the ordering of the energy eigenstates by energy unchanged.
We can therefore translate a low-energy spectral range chosen in one description into the corresponding range in the other.
The correspondence between the CFT vacua in the two descriptions that we used just above is also an immediate consequence of this result.

Equation~\eqref{eq:energy-relation} gives us another way to understand the low-energy spectral range examined in \sect{low-energy} of the main text.
Recall from the discussion of the dispersion relation of the harmonic chain in that subsection that for a lattice system described with coordinate spacing $a$, the long-wavelength condition is $|k|a\ll 1$.
In the $x$ coordinate used in ref.~\cite{MVMERA}, the coordinate spacing of the lattice sites at every layer is
\begin{equation}\label{eq:x-spacing}
 \Delta x_M=1.
\end{equation}
The long-wavelength condition thus takes the particularly simple form
\begin{equation}\label{eq:kx-long}
 |k_x|\ll 1,
\end{equation}
where $k_x$ is the Fourier wave number conjugate to $x$.
Correspondingly, for the free massless scalar field studied here, we may take the usual low-energy spectral range to be
\begin{equation}\label{eq:Ex-low}
 E_x\ll 1.
\end{equation}
By eq.~\eqref{eq:energy-relation} and $R=q\aUV$, in the $X$ coordinate this low-energy spectral range becomes
\begin{equation}\label{eq:EX-change}
 \frac{\aUV Z}{R}E_X\ll 1,
\end{equation}
or
\begin{equation}\label{eq:EX-general}
 E_X\ll\frac{q}{Z}.
\end{equation}
In particular, for Euclidean MERA with $q=1$ as studied in the main text, at the two boundaries of a complete elementary layer we have, respectively,
\begin{equation}\label{eq:EX-ends}
 \begin{aligned}
 \text{UV boundary }(Z=z)\colon&\quad E_X\ll\frac1z,\\
 \text{IR boundary }(Z=2z)\colon&\quad E_X\ll\frac{1}{2z}.
 \end{aligned}
\end{equation}
The low-energy spectral range common to the two ends is therefore
\begin{equation}\label{eq:EX-common}
 E_X\ll\frac{1}{2z},
\end{equation}
which recovers precisely the usual low-energy spectral range used in \sect{low-energy} of the main text.
Of course, the two ways of arriving at this range are consistent.
In the main text we analyzed the lattice dispersion relation in the $X$ coordinate from the outset and used eq.~\eqref{eq:spacingM} to express the lattice spacing at each layer of Euclidean MERA as a spacing in $X$.
Here we first examined the low-energy spectral range in the $x$ description and then converted it to the $X$ description.

We can now see clearly that, provided the linear map and the states at both ends are transformed together, the matching of normalized low-energy matrix elements established with one identification of Hilbert spaces remains valid with the other.
We are therefore free to use the fixed-$X$ identification in the comparison of \sect{matching} when studying the correspondence between the optimized path integral and Euclidean MERA according to the geometric criterion of Milsted and Vidal.

%% file: appendices/B-comparison.tex
\section{A more precise comparison of the two path integrals}\label{app:comparison}

The matching established in \sect{determine} does not depend on the particular forms of the four cutoff functions at high momenta. The corresponding propagation kernels, however, generally differ. Here we examine these differences for explicit boundary field configurations and then illustrate the distinction between MERA and EMERA by comparing matrix elements between suitable quantum states.

For this purpose we shall use a pair of Gaussian field profiles. We first take them to be the field configurations specified at the two ends of the elementary strip. We then construct two coherent states with these same profiles as their mean fields. The latter choice allows us to include the light-sheet path integral, corresponding to ordinary MERA, in the comparison and to illustrate rather directly the physical distinction discussed in \sect{why-emera}.

\subsection{The two kernels for fixed boundary fields}\label{sec:Bfixed}

Throughout this appendix we retain the fixed-$X$ identification of Hilbert spaces. For convenience, write $r(X)=\pI(X)$ and $u(X)=\pU(X)$ for the field configurations on the IR boundary $Z=2z$ and the UV boundary $Z=z$, respectively. As in \sect{determine}, we omit the zero mode and form the ratios below with finite-volume and momentum regulators before writing them in continuum notation.

To compare the dependence of the two kernels on the boundary fields, we remove their field-independent normalization factors and define
\begin{equation}\label{eq:Bnorm}
 \overline{\KK}_j[u,r]=\frac{\KK_j[u,r]}{\KK_j[0,0]},\qquad
 \Delta_f[u,r]=\log\frac{\overline{\KK}_f[u,r]}{\overline{\KK}_{\hyp}[u,r]} .
\end{equation}
Recall that the two path integrals involve the same classical field configuration~\eqref{eq:classical-solution} on the entire strip, with the cutoff modifying only the weight of its action density. It follows from eqs.~\eqref{eq:khyp} and~\eqref{eq:kf} that
\begin{equation}\label{eq:Bdelta}
 \Delta_f=\frac12\int_z^{2z}\!\ud Z\int_{\R}\!\ud k\,
 [1-f(|k|Z)]\left(|\partial_Z\pc|^2+k^2|\pc|^2\right).
\end{equation}
The difference between the two kernels thus comes entirely from momenta $|k|>1/(2z)$. Throughout this appendix we take $\beta_1=1$ in eq.~\eqref{eq:tails}. Since $0\le f_{\mathrm{hard}}\le\fInv\le1$, for any boundary data for which the actions are finite we have
\begin{equation}\label{eq:Bord}
 \overline{\KK}_{\hyp}[u,r]\le\overline{\KK}_{\mathrm{inv}}[u,r]\le\overline{\KK}_{\mathrm{hard}}[u,r].
\end{equation}
For $f_{\mathrm{exp}}$ and $\fstar$, on the other hand, $1-f(v)$ changes sign at $v=1+\log 2$ and $v=(1+\sqrt3)/2$, respectively, and contributions to $\Delta_f$ from different depths and momenta can partially cancel.

To examine the kernels more concretely, let us choose two Gaussian boundary profiles of unit height and equal width $\sigma$, whose centers are separated by a distance $d$. In the Fourier convention of eq.~\eqref{eq:fourier},
\begin{equation}\label{eq:Bprofiles}
 \begin{aligned}
 u(X)&=e^{-(X-d)^2/(2\sigma^2)},& u_k&=\sigma e^{-\sigma^2 k^2/2}e^{-ikd},\\
 r(X)&=e^{-X^2/(2\sigma^2)},& r_k&=\sigma e^{-\sigma^2 k^2/2}.
 \end{aligned}
\end{equation}
Write $\rho=\sigma/z$, $\delta=d/z$, $y=|k|z$ and $v=|k|Z$. For these profiles the solution~\eqref{eq:classical-solution} reads
\begin{equation}\label{eq:Bprofile-saddle}
 \pc(Z)=\frac{\sigma e^{-\sigma^2 k^2/2}}{\sinh y}
 \left[e^{-ikd}\sinh(2y-v)+\sinh(v-y)\right].
\end{equation}
Hence
\begin{equation}\label{eq:Bdensity}
 |\partial_Z\pc|^2+k^2|\pc|^2
 =\frac{2 k^2\sigma^2e^{-\sigma^2 k^2}}{\sinh^2 y}
 [\cosh y-\cos(\delta y)]\cosh(3y-2v).
\end{equation}
The integrand is even in $k$. Restricting the momentum integration to $k>0$ and using $\ud Z=\ud v/k$ and $\sigma^2 k\,\ud k=\rho^2 y\,\ud y$, we introduce the following integral over the depth of the strip:
\begin{equation}\label{eq:Bdepth}
 J_f(c;y)=\int_y^{2y}\ud v\,f(v)\cosh(c-2v),
\end{equation}
Using $J_1(3y;y)=\sinh y$ for $f\equiv1$, we obtain the two normalized kernels
\begin{equation}\label{eq:Bkernels}
 \begin{aligned}
 \overline{\KK}_{\hyp}[u,r]
 &=\exp\!\left[-2\rho^2\int_0^\infty\!\ud y\,y e^{-\rho^2y^2}
 \frac{\cosh y-\cos(\delta y)}{\sinh y}\right],\\
 \overline{\KK}_f[u,r]
 &=\exp\!\left[-2\rho^2\int_0^\infty\!\ud y\,y e^{-\rho^2y^2}
 \frac{\cosh y-\cos(\delta y)}{\sinh^2y}\,J_f(3y;y)\right].
 \end{aligned}
\end{equation}
To evaluate $J_f$, we split the integration interval at $v=1$, where the prescription for $f(v)$ changes. For $v\leq1$ a primitive of the integrand is $P_0(c,v)=-\tfrac12\sinh(c-2v)$. For $v>1$ the four choices in eq.~\eqref{eq:tails} give
\begin{equation}\label{eq:Bprimitive}
 \begin{aligned}
 P_{\mathrm{hard}}(c,v)&=0,&
 P_{\mathrm{exp}}(c,v)&=\tfrac{1}{4e}(-e^{c-v}+\tfrac13e^{3v-c}),\\
 P_{\mathrm{inv}}(c,v)&=\tfrac12\left[e^c\operatorname{Ei}(-2v)+e^{-c}\operatorname{Ei}(2v)\right],&
 P_*(c,v)&=e^{-c}\operatorname{Ei}(2v)-\frac{\cosh(c-2v)}{2v}.
 \end{aligned}
\end{equation}
Here $\operatorname{Ei}$ is the exponential integral. Denoting the appropriate primitive in eq.~\eqref{eq:Bprimitive} by $P_f$ and writing $[P]_a^b=P(c,b)-P(c,a)$, we have
\begin{equation}\label{eq:Bpieces}
 J_f(c;y)=
 \begin{cases}
 [P_0]_y^{2y}, & 0<y\leq\tfrac12,\\[2pt]
 [P_0]_y^1+[P_f]_1^{2y}, & \tfrac12<y<1,\\[2pt]
 [P_f]_y^{2y}, & y\geq1 .
 \end{cases}
\end{equation}
In particular, the hard cutoff gives $J_{\mathrm{hard}}=0$ for $y\geq1$. The corresponding factor in the normalized kernel is then constant in the two boundary fields.

\begin{figure}[!htbp]
 \centering
 \includegraphics[width=\linewidth]{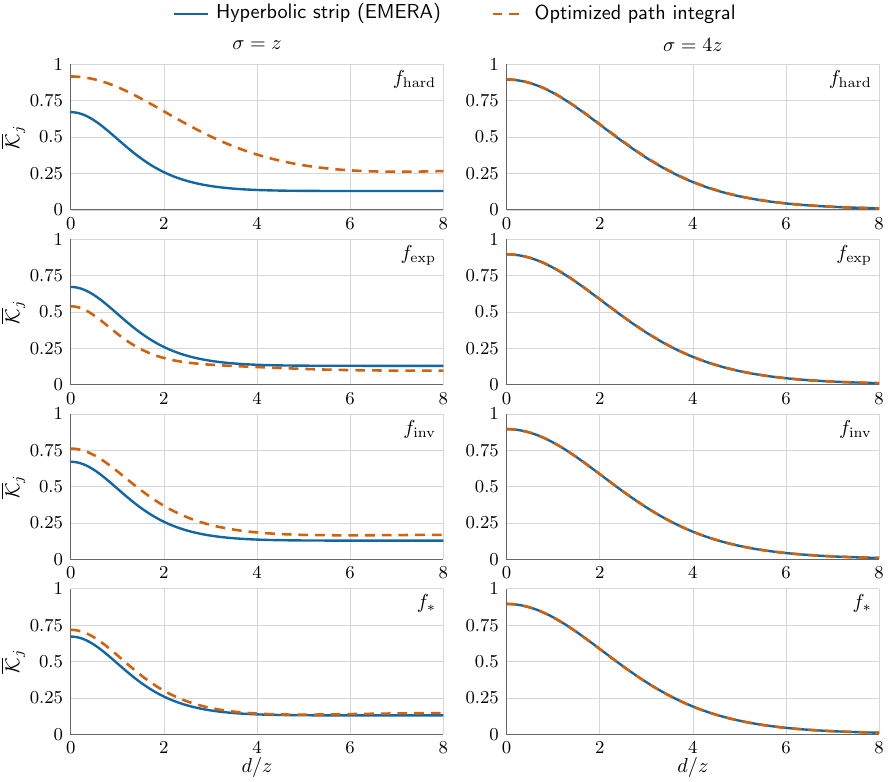}
 \caption{The two kernels in eq.~\eqref{eq:Bkernels} as the centers of the boundary profiles are moved apart. Each panel compares the hyperbolic strip (solid blue) with the optimized path integral (dashed orange) for the indicated cutoff. At $\sigma=4z$ the curves nearly coincide. Table~\ref{tab:Bfixed} resolves the differences at $d=2z$.}
 \label{fig:Bfixed}
\end{figure}

\begin{table}[!htbp]
 \centering\small
 \renewcommand{\arraystretch}{1.12}
 \begin{tabular*}{.91\linewidth}{@{\extracolsep{\fill}}lcccc@{}}
 \hline
 &\multicolumn{2}{c}{$\sigma=z$}&\multicolumn{2}{c}{$\sigma=4z$}\\
 $j$ & $\overline{\KK}_j$ & $\epsilon_j$ & $\overline{\KK}_j$ & $\epsilon_j$\\
 \hline
 $\hyp$            &0.259243& --- &0.586831& ---\\
 $\mathrm{hard}$   &0.677423& $+161.31\%$ &0.589526& $+0.4591\%$\\
 $\mathrm{exp}$    &0.183366& $-29.27\%$  &0.588022& $+0.2030\%$\\
 $\mathrm{inv}$    &0.369114& $+42.38\%$  &0.587067& $+0.0402\%$\\
 $*$               &0.299611& $+15.57\%$  &0.585942& $-0.1515\%$\\
 \hline
 \end{tabular*}
 \caption{Kernels at $d=2z$ in \fig{Bfixed}. The signed relative deviation is $\epsilon_j=\overline{\KK}_j/\overline{\KK}_{\hyp}-1$.}\label{tab:Bfixed}
\end{table}

Let us now look at \fig{Bfixed}, where we have evaluated eq.~\eqref{eq:Bkernels} for two choices of the width $\sigma$. For $\sigma=z$ the optimized path integral is quite sensitive to the choice of cutoff, and its kernel generally differs appreciably from that on the hyperbolic background. For $\sigma=4z$, by contrast, the two kernels are very close for all four cutoff functions.

The physical reason for the latter observation is simple. In the one-boundary problem of ref.~\cite{MTW}, it is the factor $e^{-2|k|(Z-Z_0)}$ in eq.~\eqref{eq:vac} that suppresses the contribution of high momenta far from the boundary (see section~3.1 and eqs.~(88)--(90) of that work). In our present two-boundary problem, the choice of boundary data can itself suppress the contributions of high momenta throughout the strip. In fact, for either Gaussian profile $a=u,r$, the fraction of its squared Fourier norm outside the momentum range common to the two kernels is
\begin{equation}\label{eq:Btail}
 \frac{\displaystyle\int_{|k|>1/(2z)}\!\ud k\,|a_k|^2}
      {\displaystyle\int_{\R}\!\ud k\,|a_k|^2}
 =\operatorname{erfc}\!\left(\frac{\rho}{2}\right).
\end{equation}
This fraction decreases from $47.95\%$ for $\sigma=z$ to $0.468\%$ for $\sigma=4z$, independently of $d$. For momenta $|k|\leq1/(2z)$, we have $f(|k|Z)=1$ throughout the strip, and the two kernels contain exactly the same factor $\KK_<$ in eq.~\eqref{eq:kernel-factorization}. At larger momenta the Gaussian suppression in eq.~\eqref{eq:Bkernels} becomes increasingly effective as $\sigma$ increases, even for the exponentially growing tail of $f_{\mathrm{exp}}$.

Table~\ref{tab:Bfixed} also reveals an interesting feature of our cutoff $\fstar$. For $\sigma=z$ and $d=2z$, it gives the closest agreement with the hyperbolic kernel among the four prescriptions. Yet for $\sigma=4z$ at the same separation, the addition of $1/(2v^2)$ to the inverse tail actually makes the agreement worse. To understand the latter behavior, note that for large $\rho$ the discrepancy in eq.~\eqref{eq:Bdelta} is dominated by momenta just above $y=1/2$, for which only a short depth interval $1<v\leq2y$ contributes. In this interval $\fstar$ enhances the action relative to the unmodified one ($\fstar(1^+)=3/2$), whereas $\fInv$ suppresses it ($\fInv(1^+)=1$). As explained in \app{cutoff}, the additional term in $\fstar$ was introduced to reproduce exactly the family of Gaussian cMERA states. This improvement in state preparation does not, in general, imply an improvement in the matching of propagation kernels.

It is important to distinguish the above comparison from the matching in \sect{determine}. A field-configuration eigenstate, even one describing a slowly varying field, is not a state in $\Sa$: setting its high-momentum Fourier components to zero fixes the corresponding oscillator coordinates, rather than placing those oscillators in their vacuum. To illustrate the matching of the linear maps on $\Sa$, we shall therefore use the Gaussian profiles to specify the mean fields of normalized quantum states instead.

\subsection{The light-sheet limit and the choice of boundary states}\label{sec:Bnull}

A further reason for working with normalized quantum states is that we would like to include ordinary MERA in the same comparison. Recall that on the infinite line Milsted and Vidal associate EMERA with the hyperbolic plane and ordinary MERA with a light sheet (eq.~(136) of ref.~\cite{MVMERA}). With the fixed-$X$ identification of Hilbert spaces, the corresponding continuum maps are proportional to $e^{-zH_X}$ and the identity, respectively, as in eq.~\eqref{eq:fixed-X-maps}. The field-basis kernel of the latter is a delta functional, rather than an ordinary function of the two boundary field configurations.

To see explicitly how this difference arises, we introduce a family of nondegenerate metrics interpolating between the hyperbolic geometry and the light-sheet limit:
\begin{equation}\label{eq:Bmetric}
 \ud s_\lambda^2=\frac{R^2}{Z^2}(\lambda^2\ud Z^2+\ud X^2),
 \qquad z\le Z\le 2z,\qquad \lambda>0 .
\end{equation}
The spatial metric on each boundary is independent of $\lambda$. The Weyl factor cancels from the classical action, and in terms of $\tau=\lambda(Z-z)$ the strip has Euclidean duration $\lambda z$, so that $\widehat V_\lambda\propto e^{-\lambda zH_X}$. In the original coordinates,
\begin{equation}\label{eq:Bsaddle}
 \begin{aligned}
 S_\lambda[\phi]&=\frac12\int_z^{2z}\ud Z\int_{\R}\ud X\,
 \left[\lambda^{-1}(\partial_Z\phi)^2+\lambda(\partial_X\phi)^2\right],\\
 \phi^{\cl}_{\lambda,k}(Z)
 &=\frac{\sinh[\lambda|k|(2z-Z)]}{\sinh(\lambda y)}u_k
 +\frac{\sinh[\lambda|k|(Z-z)]}{\sinh(\lambda y)}r_k .
 \end{aligned}
\end{equation}
Substituting the solution in the action and integrating by parts, we find
\begin{equation}\label{eq:Braw}
 \begin{aligned}
 \KK_\lambda[u,r]&=\NN_\lambda e^{-S_{\lambda,\cl}[u,r]},\\
 S_{\lambda,\cl}&=\frac12\int_{\R}\ud k\,
 \frac{|k|}{\sinh(\lambda y)}
 \left[\cosh(\lambda y)(|u_k|^2+|r_k|^2)-2\operatorname{Re}(u_k^*r_k)\right].
 \end{aligned}
\end{equation}
At $\lambda=1$ this is the hyperbolic kernel. As $\lambda\to0^+$, the leading term depends only on the difference of the two fields. For the profiles~\eqref{eq:Bprofiles} we find
\begin{equation}\label{eq:Bshort}
 S_{\lambda,\cl}=\frac{1}{2\lambda z}\int_{\R}\ud X\,|u-r|^2+O(\lambda)
 =\frac{\sqrt{\pi}\,\rho}{\lambda}\left(1-e^{-\delta^2/(4\rho^2)}\right)+O(\lambda).
\end{equation}
In taking this limit we must retain the normalization. With the usual normalization of $e^{-\lambda z H_X}$, each independent real oscillator contributes, to leading order, the heat kernel
\begin{equation}\label{eq:Bheat}
 \frac{1}{\sqrt{2\pi\lambda z}}\exp\!\left[-\frac{(Q-Q')^2}{2\lambda z}\right]
 \ \xrightarrow[\lambda\to0^+]{}\ \delta(Q-Q')
\end{equation}
in the sense of distributions. Taking the product over oscillators gives the kernel of the identity (cf.\ eqs.~(255)--(257) of ref.~\cite{MVMERA}),
\begin{equation}\label{eq:Bnull}
 \KK_{\mathrm M}[u,r]={}_{\phi}\langle u|\mathbf 1|r\rangle_{\phi}=\delta[u-r].
\end{equation}
The delta functional in eq.~\eqref{eq:Bnull} is physically quite different from the constant kernel obtained for a momentum mode removed by the hard cutoff. Moreover, the field-basis comparison in eq.~\eqref{eq:Bnorm} cannot be extended to the light sheet by simply inserting this delta functional: the proposed normalization would involve $\delta[0]$. For $d\ne0$ the pair of profiles~\eqref{eq:Bprofiles} lies outside the support of this distribution, whereas at $d=0$ there is no finite pointwise value of the kernel.

We instead keep the same two profiles while allowing the field to fluctuate about them as it does about zero in the CFT vacuum. More explicitly, for each $a=u,r$ we construct the normalized coherent state
\begin{equation}\label{eq:Bdisplace}
 \ket{a}_{\mathrm c}=\exp\left[-i\int_{\R}\ud X\,a(X)\hp(X)\right]\ket{0}.
\end{equation}
Its wave functional in the field basis is
\begin{equation}\label{eq:Bpsi}
 \Psi_a[\chi]=\langle\chi|a\rangle_{\mathrm c}
 =\mathcal C\exp\!\left[-\frac12\int_{\R}\ud k\,|k|\,|\chi_k-a_k|^2\right].
\end{equation}
In this state the mean field is $a(X)$ and the mean conjugate momentum vanishes, while their fluctuations are those of the vacuum. The parameter $\sigma$ thus retains its original meaning as the spatial width of the Gaussian field profile, now interpreted as a mean field rather than a sharply specified field configuration.

\subsection{Comparing MERA, EMERA and the optimized path integral}\label{sec:Bcompare}

We now compare the optimized path integral, the hyperbolic path integral and the light-sheet path integral between the same pair of coherent states. We denote the matrix elements associated with the latter two geometries by $\mathcal A_{\mathrm E}\equiv\mathcal A_{\hyp}$ and $\mathcal A_{\mathrm M}$, respectively. Here and below these are continuum quantities; their identification with matrix elements of the lattice tensor networks is understood in the low-energy sense of \sect{low-energy}.

Following the normalization in eq.~\eqref{eq:comparison}, we compute
\begin{equation}\label{eq:Bamp}
 \mathcal A_j=
 \frac{{}_{\mathrm c}\langle u|\widehat V_j|r\rangle_{\mathrm c}}
 {\langle 0|\widehat V_j|0\rangle}
 =\frac{\int\DD\chi\,\DD\xi\,\Psi_u^*[\chi]\,\KK_j[\chi,\xi]\,\Psi_r[\xi]}
 {\int\DD\chi\,\DD\xi\,\Psi_0^*[\chi]\,\KK_j[\chi,\xi]\,\Psi_0[\xi]} .
\end{equation}
Here $\Psi_0$ is the vacuum wave functional. Notice that, unlike the normalization in eq.~\eqref{eq:Bnorm}, the denominator involves integration over the fields at both boundaries. For the light sheet, eq.~\eqref{eq:Bnull} reduces the normalized matrix element to the overlap of the two coherent states,
\begin{equation}\label{eq:Boverlap}
 \mathcal A_{\mathrm M}
 =\int\DD\chi\,\Psi_u^*[\chi]\Psi_r[\chi]
 =\exp\!\left[-\frac14\int_{\R}\ud k\,|k|\,|u_k-r_k|^2\right].
\end{equation}

\begin{figure}[!htbp]
 \centering
 \includegraphics[width=\linewidth]{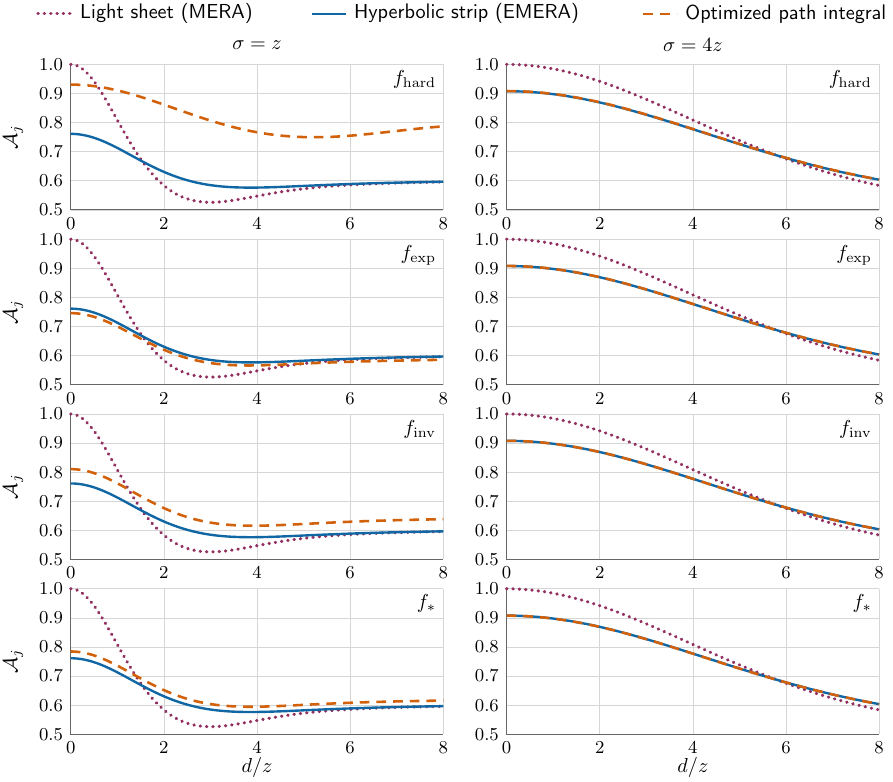}
 \caption{Vacuum-normalized matrix elements~\eqref{eq:Bthree} between coherent states with the same mean profiles as the fixed fields in \fig{Bfixed}. The dotted curve gives the light-sheet overlap. The solid and dashed curves give the hyperbolic and optimized strip amplitudes, respectively.}
 \label{fig:Bcoh}
\end{figure}

For the two strip path integrals, the field configurations $\chi$ and $\xi$ entering eq.~\eqref{eq:Bamp} are independent integration variables. It is convenient to write their full propagation kernels in quadratic form,
\begin{equation}\label{eq:Bquad}
 \KK_j[\chi,\xi]=\NN_j\exp\!\left[-\frac12\int_{\R}\ud k\,|k|\,\mathbf x_k^\dagger T_j(y)\mathbf x_k\right],
 \qquad \mathbf x_k=(\chi_k,\xi_k)^{\mathsf T}.
\end{equation}
Substitution of the solution~\eqref{eq:classical-solution} into eq.~\eqref{eq:kf} gives three terms proportional to $\cosh(4y-2v)$, $\cosh(2y-2v)$ and $\cosh(3y-2v)$, multiplying $|\chi_k|^2$, $|\xi_k|^2$ and $-2\operatorname{Re}(\chi_k^*\xi_k)$, respectively. Thus the depth integral~\eqref{eq:Bdepth} also determines the full quadratic form. Together with eq.~\eqref{eq:Braw} at $\lambda=1$, this gives
\begin{equation}\label{eq:Bmat}
 T_f=\frac{1}{\sinh^2y}
 \begin{pmatrix}
 J_f(4y;y)&-J_f(3y;y)\\
 -J_f(3y;y)&J_f(2y;y)
 \end{pmatrix},\qquad
 T_{\hyp}=\frac{1}{\sinh y}
 \begin{pmatrix}\cosh y&-1\\-1&\cosh y\end{pmatrix}.
\end{equation}
Let $\mathbf w_k=(u_k,r_k)^{\mathsf T}$. Apart from the common factor $|k|/2$, the quadratic expression in the exponent of the numerator of eq.~\eqref{eq:Bamp} is
\[
 (\mathbf x_k-\mathbf w_k)^\dagger(\mathbf x_k-\mathbf w_k)
       +\mathbf x_k^\dagger T_j\mathbf x_k .
\]
Completing the square shifts the center to $(I+T_j)^{-1}\mathbf w_k$. The Gaussian integral over the independent real field coordinates is then the same as in the denominator. All determinants cancel and we obtain
\begin{equation}\label{eq:Bsmear}
 -\log\mathcal A_j=\frac12\int_{\R}\ud k\,|k|\,\mathbf w_k^\dagger G_j(y)\mathbf w_k,
 \qquad G_j=I-(I+T_j)^{-1}.
\end{equation}
The action density and the four weights are nonnegative, so $T_f$ is positive semidefinite. Thus $I+T_f$ is positive definite even where the hard cutoff gives $T_f=0$. For the hyperbolic strip,
\begin{equation}\label{eq:BGhyp}
 G_{\hyp}(y)=\frac12\begin{pmatrix}1&-e^{-y}\\-e^{-y}&1\end{pmatrix}.
\end{equation}
For the profiles~\eqref{eq:Bprofiles}, write $\mathbf w_k=\sigma e^{-\sigma^2k^2/2}\mathbf b$ for $k>0$, with $\mathbf b=(e^{-i\delta y},1)^{\mathsf T}$. Equations~\eqref{eq:Boverlap} and~\eqref{eq:Bsmear} now give
\begin{equation}\label{eq:Bthree}
 \begin{aligned}
 -\log\mathcal A_{\mathrm M}
 &=\rho^2\int_0^\infty\!\ud y\,y e^{-\rho^2y^2}[1-\cos(\delta y)],\\
 -\log\mathcal A_{\mathrm E}
 &=\rho^2\int_0^\infty\!\ud y\,y e^{-\rho^2y^2}[1-e^{-y}\cos(\delta y)],\\
 -\log\mathcal A_f
 &=\rho^2\int_0^\infty\!\ud y\,y e^{-\rho^2y^2}\,\mathbf b^\dagger G_f(y)\mathbf b.
 \end{aligned}
\end{equation}
The results are shown in \fig{Bcoh}. In particular, at $d=0$ the initial and final states coincide. Ordinary MERA, in the effective description by the light-sheet path integral, gives $\mathcal A_{\mathrm M}=1$. The Euclidean evolution associated with the hyperbolic path integral, however, suppresses the excited components of this state, precisely as discussed in \sect{why-emera}. This effect is also present in the optimized path integral for all four choices of cutoff: at $d=0$ the two strip integrals in eq.~\eqref{eq:Bthree} are nonnegative and share the strictly positive factor $1-e^{-y}$ for $0<y\leq1/2$. Thus both $\mathcal A_{\mathrm E}$ and $\mathcal A_f$ are less than one. This ordering need not hold between distinct states, as is evident from the crossings in the right column of \fig{Bcoh}.

Of particular interest is the right column of \fig{Bcoh}: the optimized and hyperbolic path integrals agree closely with one another, while remaining distinguishable from the light-sheet path integral. In fact, the discrepancies in these two comparisons have quite different dependences on the width of the mean field profiles.

For the comparison of the two strip path integrals, recall that $G_f=G_{\hyp}$ exactly for $0<y\leq1/2$. For $y>1/2$, the inequality $0\leq G_j\leq I$ follows from $T_j\geq0$, so that $|\mathbf b^\dagger(G_f-G_{\hyp})\mathbf b|\leq\mathbf b^\dagger\mathbf b=2$. It follows that
\begin{equation}\label{eq:Bbound}
 \left|\log\frac{\mathcal A_{\mathrm E}}{\mathcal A_f}\right|
 \leq 2\rho^2\int_{1/2}^\infty\ud y\,y e^{-\rho^2y^2}
 =e^{-\rho^2/4}.
\end{equation}
This bound holds for all separations $d$ and all four cutoff functions.

By contrast, for the hyperbolic strip and the light sheet, substituting $t=\rho y$ in eq.~\eqref{eq:Bthree} gives
\begin{equation}\label{eq:Basymptotic}
 \begin{aligned}
 \log\frac{\mathcal A_{\mathrm M}}{\mathcal A_{\mathrm E}}
 &=\int_0^\infty\ud t\,t e^{-t^2}(1-e^{-t/\rho})\cos(\delta t/\rho)\\
 &=\frac{1}{\rho}\int_0^\infty\ud t\,t^2 e^{-t^2}+O(\rho^{-2})
 =\frac{\sqrt{\pi}}{4\rho}+O(\rho^{-2})
 \end{aligned}
\end{equation}
as $\rho\to\infty$ at fixed $\delta=d/z$. By eq.~\eqref{eq:Bbound}, the same leading term is obtained for the optimized path integral in place of the hyperbolic one. Thus, although all three amplitudes tend to unity in this limit, the effect of Euclidean evolution in both strip path integrals is of order $z/\sigma$, whereas the discrepancy between the two strip amplitudes is exponentially small in $(\sigma/z)^2$. In other words, increasing $\sigma$ improves the agreement with the hyperbolic path integral much more rapidly than with the light-sheet path integral.

We can also illustrate the exact matching on $\Sa$ without taking the large-$\sigma$ limit. To do so, we remove the high-momentum tails of the Gaussian profiles by setting $u_k=r_k=0$ for $|k|>1/(2z)$ in the \emph{mean fields} of eq.~\eqref{eq:Bpsi}. Notice that we are not restricting the integration variables $\chi_k,\xi_k$ in eq.~\eqref{eq:Bamp}. Rather, the displacement in eq.~\eqref{eq:Bdisplace} now acts only on the low-momentum modes, leaving the remaining modes in their vacuum. Both coherent states therefore belong to $\Sa$, and eq.~\eqref{eq:freematch} guarantees that $\mathcal A_f=\mathcal A_{\mathrm E}$ for all four cutoff prescriptions.

For instance, choosing $\sigma=4z$ and $d=2z$ and restricting the mean fields in this way amounts to truncating the integrals in eq.~\eqref{eq:Bthree} at $y=1/2$. We obtain
\begin{equation}\label{eq:Bband}
 \mathcal A_f=\mathcal A_{\mathrm E}\simeq 0.875141,\qquad
 \mathcal A_{\mathrm M}\simeq 0.946647 .
\end{equation}
We thus have a concrete example in which the optimized path integral and the hyperbolic path integral give exactly the same normalized matrix element, yet both differ from the light-sheet path integral.

It is worth recalling that membership in $\Sa$ does not require a bound on the total excitation energy. The coherent-state example illustrates the matching on this larger set; it is not necessary to assume that the states lie in the low-energy set $\Sb$ used to identify the lattice tensor network. For the case $q=1$ considered in the main text, it is the inclusion $\Sb\subseteq\Sa$ that allows us to carry the exact continuum matching over to the low-energy comparison with the tensor network, in the sense of eq.~\eqref{eq:equal-accuracy}.

%% file: appendices/C-cutoff.tex
\section{On the cutoff function \texorpdfstring{$\fstar$}{f*}}\label{app:cutoff}

Of the three cutoff prescriptions studied in ref.~\cite{MTW}, the inverse cutoff $\fInv$ comes closest to reproducing the structure of the reference state of the usual Gaussian cMERA.
The appealing feature of this cutoff function is that in the high-momentum limit the states prepared at different scales by the optimized path integral have a structure similar to that of the Gaussian cMERA reference state.
The agreement, however, is not exact.
In fact, one can show that adjusting the parameter $\beta_1$ in $\fInv$ alone cannot simultaneously meet the following two requirements.
\begin{enumerate}
 \item Recover the structure of the CFT vacuum exactly throughout the momentum region below the cutoff.
 \item Recover the structure of the usual Gaussian cMERA reference state exactly throughout the momentum region above the cutoff.
\end{enumerate}
We therefore ask the following question.
Since we already know the states constructed at different scales by the usual Gaussian cMERA, can we take this family of states as our target and work backwards to find a suitable cutoff function for the path integral?
This is the motivation for constructing $\fstar$.

Let us first recall more explicitly the cMERA state at scale $u$ introduced in \sect{paradox} of the main text (eq.~(54) of ref.~\cite{MTW}),
\begin{equation}\label{eq:cmera-p}
 \ket{\Psi(u)}=
 \left[\prod_{|p|<\Lambda}\ket{0_p}\right]\otimes
 \left[\prod_{|p|>\Lambda}\ket{\Omega_\Lambda^p}\right],
\end{equation}
where $\Lambda=1/\epsilon$ is the UV momentum cutoff in the cMERA construction.
The factors $\ket{0_p}$ and $\ket{\Omega_\Lambda^p}$ come from the two states
\begin{equation}\label{eq:vac-and-ref}
 \ket{0}=\bigotimes_p\ket{0_p},\qquad
 \ket{\Omega_\Lambda}=\bigotimes_p\ket{\Omega_\Lambda^p},
\end{equation}
respectively.
The former is the vacuum of the free massless scalar field and the latter the reference state with no real-space entanglement chosen in ref.~\cite{MTW} to construct cMERA.
Specifically, the authors took $\ket{\Omega_\Lambda}$ to be the ground state of the auxiliary Hamiltonian
\begin{equation}\label{eq:auxiliary}
 H_\Lambda=\frac12\int\ud x\,\left[\pi(x)^2+\Lambda^2\phi(x)^2\right].
\end{equation}
Since it contains no spatial gradient term, with a real-space lattice regularization this Hamiltonian describes precisely a set of independent harmonic oscillators, all of frequency $\Lambda$.
Its ground state therefore has no real-space entanglement.
On the other hand, Fourier expanding this Hamiltonian and that of the free massless scalar field,
\begin{equation}\label{eq:two-H}
 \begin{aligned}
 H_\Lambda&=\frac12\int_{\R}\ud p\,\left[\pi_p\pi_{-p}+\Lambda^2\phi_p\phi_{-p}\right],\\
 H_{\CFT}&=\frac12\int_{\R}\ud p\,\left[\pi_p\pi_{-p}+p^2\phi_p\phi_{-p}\right],
 \end{aligned}
\end{equation}
we see that in momentum space each describes a set of decoupled harmonic oscillators.
The frequencies of the former are all $\Lambda$, while those of the latter are $|p|$.
The two ground-state wave functionals are therefore
\begin{equation}\label{eq:ground-functionals}
 \begin{aligned}
 \Psi_{\Omega_\Lambda}[\varphi]&\propto
 \exp\left[-\frac12\int_{\R}\ud p\,\Lambda|\varphi_p|^2\right],\\
 \Psi_0[\varphi]&\propto
 \exp\left[-\frac12\int_{\R}\ud p\,|p||\varphi_p|^2\right].
 \end{aligned}
\end{equation}
The product structure of the cMERA state at scale $u$ then gives
\begin{equation}\label{eq:psi-u}
 \Psi_u[\varphi^{(u)}]\propto
 \exp\left[-\frac12\int_{\R}\ud p\,\min(|p|,\Lambda)|\varphi_p^{(u)}|^2\right].
\end{equation}

As emphasized just after eq.~(54) of ref.~\cite{MTW}, however, the momentum $p$ used here is defined with respect to a scale-dependent spatial coordinate.
To compare directly with the optimized path integral in \sect{review}, we must still express this wave functional in the original spatial coordinate $X$ used there.
Writing the spatial coordinate at scale $u$ as
\begin{equation}\label{eq:xu}
 x_u=e^u X,
\end{equation}
we have the following relation between the Fourier momenta $p$ and $k$ conjugate to $x_u$ and $X$, respectively,
\begin{equation}\label{eq:p-k}
 p=e^{-u}k.
\end{equation}
For the scalar field of scaling dimension zero studied here, the two coordinate descriptions of the same field configuration satisfy
\begin{equation}\label{eq:field-u}
 \varphi^{(u)}(x_u)=\varphi(X).
\end{equation}
It follows immediately from the definition of the Fourier transform that
\begin{equation}\label{eq:field-p}
 \varphi_p^{(u)}=e^u\varphi_k.
\end{equation}
The integral in the exponent of the wave functional above can thus be rewritten as
\begin{equation}\label{eq:rewrite-u}
 \begin{aligned}
 &\int_{\R}\ud p\,\min(|p|,\Lambda)|\varphi_p^{(u)}|^2\\
 &\qquad=\int_{\R}\ud k\,e^{-u}\min(e^{-u}|k|,\Lambda)e^{2u}|\varphi_k|^2\\
 &\qquad=\int_{\R}\ud k\,\min(|k|,\Lambda e^u)|\varphi_k|^2.
 \end{aligned}
\end{equation}
Finally, with the identification of scales adopted in ref.~\cite{MTW},
\begin{equation}\label{eq:scale-id}
 Z_0=\epsilon e^{-u},
\end{equation}
or $\Lambda e^u=1/Z_0$, we obtain the wave functional of the cMERA state at this scale in the original spatial coordinate $X$,
\begin{equation}\label{eq:psi-M}
 \Psi_{M,Z_0}[\varphi]\propto
 \exp\left[-\frac12\int_{\R}\ud k\,a_M(k,Z_0)|\varphi_k|^2\right],
\end{equation}
where
\begin{equation}\label{eq:am}
 a_M(k,Z_0)=
 \begin{cases}
 |k|,& |k|Z_0\leq 1,\\[2pt]
 \dfrac{1}{Z_0},& |k|Z_0>1.
 \end{cases}
\end{equation}
This is the state we would like to prepare exactly at each scale by means of the optimized path integral.

Let us now return to the one-boundary optimized path integral introduced in \sect{review}.
Take the semi-infinite region
\begin{equation}\label{eq:half-plane}
 Z\in[Z_0,\infty),\qquad X\in\R.
\end{equation}
On its open boundary $Z=Z_0$ specify the field configuration
\begin{equation}\label{eq:open-bc}
 \phi(Z_0,X)=\varphi(X).
\end{equation}
The Fourier components of the corresponding classical free field solution are
\begin{equation}\label{eq:decaying-mode}
 \pc(Z)=\varphi_k e^{-|k|(Z-Z_0)}.
\end{equation}
Following the prescription of ref.~\cite{MTW}, we introduce the cutoff function $f(|k|Z)$ when evaluating the on-shell action. The resulting wave functional is
\begin{equation}\label{eq:single-kernel}
 \begin{aligned}
 \Psi_{f,Z_0}[\varphi]\propto\exp\biggl\{&
 -\frac12\int_{Z_0}^\infty\ud Z\int_{\R}\ud k\, f(|k|Z)\\
 &\times\left[|\partial_Z\pc(Z)|^2+k^2|\pc(Z)|^2\right]\biggr\}.
 \end{aligned}
\end{equation}
Substitution of the classical solution gives
\begin{equation}\label{eq:emb1}
 \Psi_{f,Z_0}[\varphi]\propto
 \exp\left[-\frac12\int_{\R}\ud k\,a_f(k,Z_0)|\varphi_k|^2\right],
\end{equation}
where
\begin{equation}\label{eq:af}
 a_f(k,Z_0)=2|k|^2\int_{Z_0}^\infty\ud Z\,
 f(|k|Z)e^{-2|k|(Z-Z_0)}.
\end{equation}
Expression~\eqref{eq:emb1} is in fact precisely eq.~\eqref{eq:emb} of the main text, where we omitted the details of this derivation for brevity.

We now wish to find a function $\fstar$ such that, for every depth $Z_0>0$ and every nonzero momentum $k$,
\begin{equation}\label{eq:afam}
 a_{f_*}(k,Z_0)=a_M(k,Z_0).
\end{equation}
This poses an inverse problem for an integral equation. We solve it as follows.

Introduce two dimensionless variables
\begin{equation}\label{eq:yv}
 y=|k|Z_0,\qquad v=|k|Z.
\end{equation}
Then
\begin{equation}\label{eq:af-y}
 a_f(k,Z_0)=2|k|\int_y^\infty\ud v\, f(v)e^{-2(v-y)}.
\end{equation}
To solve this integral equation, temporarily define
\begin{equation}\label{eq:fy}
 F(y):=\frac{a_f(k,Z_0)}{|k|}.
\end{equation}
We then have
\begin{equation}\label{eq:F-int}
 F(y)=2e^{2y}\int_y^\infty\ud v\, f(v)e^{-2v}.
\end{equation}
Differentiation with respect to $y$ gives, almost everywhere,
\begin{equation}\label{eq:F-diff}
 \begin{aligned}
 F'(y)&=4e^{2y}\int_y^\infty\ud v\, f(v)e^{-2v}-2f(y)\\
 &=2F(y)-2f(y).
 \end{aligned}
\end{equation}
We therefore find
\begin{equation}\label{eq:inverse}
 f(y)=F(y)-\frac12 F'(y).
\end{equation}
For the target width~\eqref{eq:am}, we have $F(y)=\min\{1,1/y\}$. We apply eq.~\eqref{eq:inverse} separately on $0<y<1$ and $y>1$, since $F$ is not differentiable at $y=1$. The integral in eq.~\eqref{eq:F-int} does not fix the value at this single point. Taking $\fstar(1)=1$ in accordance with eq.~\eqref{eq:fproperty}, we obtain
\begin{equation}\label{eq:fstar}
 \fstar(v)=
 \begin{cases}
 1,&v\leq 1,\\[3pt]
 \dfrac1v+\dfrac{1}{2v^2},&v>1.
 \end{cases}
\end{equation}
This is our fourth cutoff function.